\documentclass[
    aip,
    amsmath,amssymb,
    reprint,
    letterpaper
]{revtex4-2}

\usepackage{graphicx}
\usepackage{bm}

\usepackage[utf8]{inputenc}
\usepackage[T1]{fontenc}
\usepackage{mathptmx}
\usepackage{etoolbox}
\usepackage{hyperref}

\usepackage{xcolor}
\definecolor{blackaZ}{rgb}{0,0,0}

\def\hl#1{\textcolor{black}{#1}}

\newif\ifshowrevisions
\showrevisionstrue

\newenvironment{revision}
{%
  \begingroup
  \ifshowrevisions
    \color{blackaZ}%
  \fi
}
{%
  \endgroup
}

\graphicspath{{Fig/}}

\makeatletter
\def\@email#1#2{%
 \endgroup
 \patchcmd{\titleblock@produce}
  {\frontmatter@RRAPformat}
  {\frontmatter@RRAPformat{\produce@RRAP{*#1\href{mailto:#2}{#2}}}\frontmatter@RRAPformat}
  {}{}
}%
\makeatother
\begin{document}


\title[AC Contact Resistance of Metal-Semiconductor Interface at THz Frequency for Thin-Film Transistors]{AC Contact Resistance of Metal-Semiconductor Interface at THz Frequency for Thin-Film Transistors}

\author{M. A. Faisal}
\affiliation{Department of Nuclear Engineering and Radiological Sciences, University of Michigan, Ann Arbor, Michigan 48109-2104, United States}
\author{Chun Yun Kee}
\affiliation{Science, Mathematics and Technology (SMT), Singapore University of Technology and Design, 8 Somapah Road, 487372, Singapore}
\author{Peng Zhang}
\affiliation{Department of Nuclear Engineering and Radiological Sciences, University of Michigan, Ann Arbor, Michigan 48109-2104, United States}
\email{umpeng@umich.edu}
\author{L. K. Ang}
\affiliation{Science, Mathematics and Technology (SMT), Singapore University of Technology and Design, 8 Somapah Road, 487372, Singapore}
\email{ricky\_ang@sutd.edu.sg}

\date{\today}

\begin{abstract}
Minimizing contact resistance at metal–semiconductor or metal-oxide interfaces is important for charge injection and the performance of electronics. In this work, we identify an abnormal phenomenon at THz frequency that the total contact resistance of the interface can be lower than the summation of resistance from individual contact materials, yielding an effective negative AC contact resistance. \hl{Such a negative value corresponds to lower power dissipation in the metal--semiconductor heterostructure than the bulk reference.} Using metal–oxide contacts from thin-film transistors (TFT) as examples, we determine the operating conditions for this abnormal regime for both edge (lateral) and top/bottom (vertical) contacts at the sub-100 nm scale, which are highly sensitive on the electrical properties of the materials and size of the contacts (length, width, and thickness). For more complicated geometries, the numerically simulated electric fields can be applied to our model to calculate the AC contact resistance.  Our model provides a useful tool to minimize AC contact resistance by using suitable materials (a-Si, IGZO, ITO, ZnO, and other widely used oxides) and optimizing device geometries for next-generation high frequency THz electronics.
\end{abstract}

\maketitle

\begin{center}
\small
\textit{The following article has been accepted by Applied Physics Reviews.
After it is published, it will be found at
\url{https://pubs.aip.org/aip/apr}.}
\end{center}

\section{\label{sec:level2}Introduction}
Electrical contact \cite{slade2017electrical, Holm1967-hp} is important for nearly all types of electronics at its interface of dissimilar materials that the current flows through the microscopic asperities at the interface. It is also critical to two-dimensional (2D) materials-based metal-2D semiconductor contacts to achieve low DC contact resistance \cite{liu2018approaching,wang2019van,shen2021ultralow}.
For example, atomically flat metal thin films being laminated onto 2D semiconductors without direct chemical bonding approaching the Schottky–Mott limit was realized \cite{liu2018approaching}. Ultralow contact resistance by using 3D metal and a few layers MoS2 at 800 $\Omega~\mu m$ was reported \cite{wang2019van}, and further improvement to 123 $\Omega~\mu m$ was accomplished by using semimetallic bismuth electrode \cite{shen2021ultralow}.
It is likewise crucial for thin-film transistors (TFTs) for which their metal-oxide interfaces are based on oxides and amorphous semiconductors—specifically IGZO, ZnO, ITO, and a-Si, where optimized source/drain contacts will govern RF performance and scaling \cite{Nomura2004_Nature_IGZO_TFT,Shi2024_ACSNano_IGZO_Contact,Chai2023_ACSAELM_ZnO_TFT,Tian2018_npjFlex_aSi_TFT}. 
The effect of gate insulator also plays an important role in the performance \cite{huang2022high,knobloch2022improving,yang2022van}. 
Compared to DC contact resistance models \cite{zhang2010scaling,zhang2014exact,banerjee2020reducing}, there are relatively few studies for AC contact resistance operating at high frequencies that will be important for the development of electronics operating at 100s GHz and above for future communications. 
A recent paper \cite{kim2022monolayer} has reported non-volatile switches fabricated from monolayer $MoS_2$-hbN in a metal–insulator–metal (MIM) structure, which can operate at 100s GHz \cite{hus2021observation}, as improved rapidly from 10s GHz \cite{kim2020analogue,kim2018zero}. 

It is of interest to study high frequency AC contact resistance for different types of contacts with different materials (metal-metal, metal-semiconductor, metal-oxide), with different configurations (vertical, lateral, non-uniform) and at different length scales from nm to $\mu$m dimensions. 
For practical TFT stacks such as Al/ZnO, Al/IGZO, Cu/ITO, and Mo/a-Si, where contact engineering at sub-100-nm scales critically affects figures of merit \cite{Nomura2004_Nature_IGZO_TFT,Shi2024_ACSNano_IGZO_Contact,Chai2023_ACSAELM_ZnO_TFT,Tian2018_npjFlex_aSi_TFT}. 
Thus, it is essential to have a consistent multi-dimensional model that can effectively incorporate the material properties of 2D/3D metals/semiconductors or metal/oxide at different configurations of the contacts. 
The model presented in this paper goes beyond the simple metal-metal contacts \cite{antoulinakis2020theory}, which reported AC contact resistance may become negative. \hl{For the same applied current, a negative contact resistance corresponds to a reduction in real power dissipation relative to the separately calculated bulk reference.} 
One may wonder if this unexpected effect can be realized in arbitrarily dissimilar materials like metal-semiconductor operated at high frequency THz regime.


\begin{figure*}
\centering
\includegraphics[width=1\linewidth]{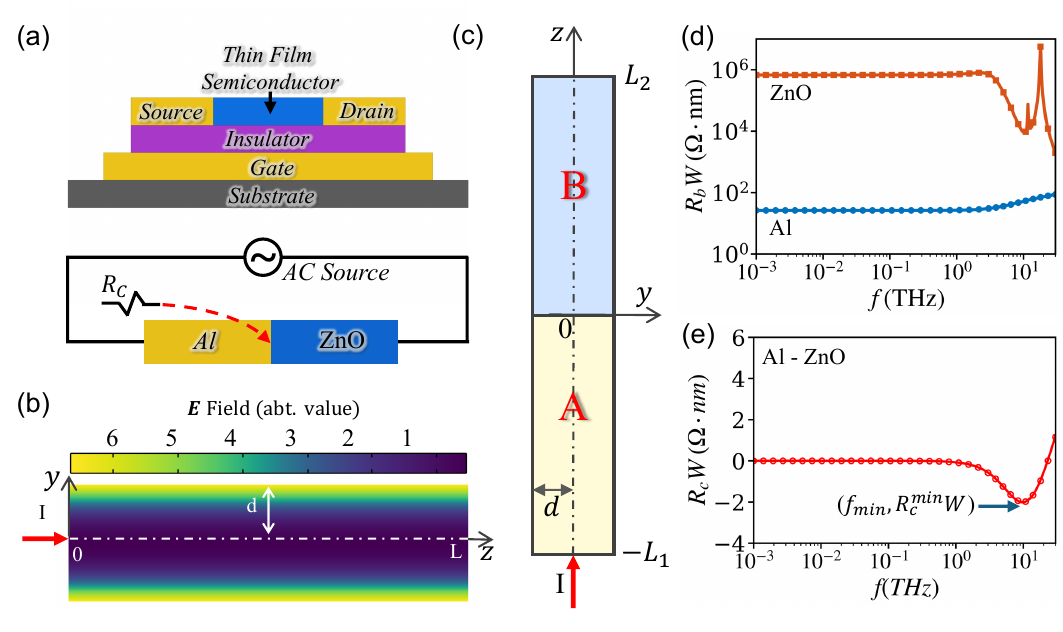}
\caption{(a) Schematic of a thin-film transistor illustrating the lateral connection (edge contact) between a metal and a semiconductor. (b) Cartesian slab with length $L$, thickness $2d$, and width $W$ (into the page). (c) Geometry of two laterally connected Cartesian slabs, where material A has length $L_1$ and material B has length $L_2$. Both slabs have  thickness $2d$ and width $W$ (into the page). \hl{(d) Calculated AC bulk resistance as a function of frequency (1~GHz--30~THz) for Al and ZnO} with $d=55$~nm, and $L=L_1=L_2=2d$. (e) Calculated AC contact resistance of the Al--ZnO heterostructure obtained from the real part of Eq.~\ref{eq:Z_c} across the frequency range 1~GHz--30~THz when the Al and ZnO bulks in (d) are connected together. The dc conductivities and relaxation times are specified in Table~I, \hl{while ZnO uses the frequency dependent dielectric response $\epsilon_{\mathrm{b}}(\omega)$ described in Supplementary Material, Sec.~S1}. Solid lines correspond to the analytical model, while markers denote COMSOL simulation results. \hl{As shown in Fig. S1 of the Supplementary Material, using a frequency dependent \(\epsilon_b(\omega)\) only slightly changes the values of the minimal contact resistance and the corresponding frequency at which it occurs when compared to the case of constant \(\epsilon_b\). The frequency dependence of \(\epsilon_b(\omega)\) is not necessary to capture this general abnormal phenomena of negative contact resistance for metal-semiconductor contacts at high frequency.}}
\label{fig:1}
\end{figure*}

A key parameter of the performance of a transistor is the cut-off frequency ($f_T$).
With cut-off frequencies of TFTs extending into the GHz regime \cite{li2019Nanometrethin} and theoretical models demonstrating high sensitivity to sub-THz and THz frequency \cite{shur2023}, TFTs are emerging as viable candidates for future 6G communication technologies.
However, as pointed out by Klauk \cite{klauk2018Will}, reducing channel length to enhance $f_T$ has rendered contact resistance becoming an important limiting factor.
Traditionally, contact properties are investigated using atomic-scale approaches \cite{lee2024Origin}, charge injection \cite{wang2022Modeling} or equivalent circuit models \cite{fjeldly1998Introductiona,lee1993Semiconductor,liu2018Compact,munzenrieder2014Contact}; however, high-frequency AC contact resistance inducing skin effect complicating the effect of current crowding at the interface is not yet explored.
As operating frequencies continue to rise, full EM treatment is necessary as the device dimensions become comparable to the wavelength, to provide insight into constriction resistance that contribute to the contact resistance.
Interestingly, our proposed model reveals that within a frequency window, the contact interface can become less resistive than the DC baseline, that may lead to reduced heat dissipation. This arises from the interplay between skin depth and film thickness, which creates smoother current profile compared to the DC case. This geometric effect at AC frequency could be exploited to effectively reduce the overall contact resistance.

In this paper, we develop such a general model to identify the operating conditions on minimizing the AC contact resistance by including the effects of frequency-dependent resistance and skin depth \cite{frei1960skin}, relaxation time on electrical conductivity \cite{harris1953conductance} and displacement current. 
Different AC metal-X (X = semiconductor or oxide) contact resistances are calculated as a function of frequencies, material properties, different device geometries (lateral and vertical), and different sizes (width and length). 
The operating conditions for the minimal AC contact resistance are identified for lateral contact and very low contact resistance (near zero) for vertical contact. 
We further contextualize these results for practical contacts using X = IGZO, ZnO, ITO and a-Si for both lateral and vertical contacts to provide realistic parameters for future experimental verification in TFTs settings \cite{Nomura2004_Nature_IGZO_TFT,Shi2024_ACSNano_IGZO_Contact,Chai2023_ACSAELM_ZnO_TFT,Tian2018_npjFlex_aSi_TFT}. 

\section{\label{sec:level1}Results and Discussions}
The first step of our model to determine the AC resistance of a given material is by solving Maxwell’s equations in the frequency domain. 
We consider a conducting slab of length \(L\), thickness \(2d\), and width W (into the page) as presented in Fig. \ref{fig:1}(b).
The slab is subjected to a time-harmonic excitation current $\mathbf{I} = I_0 e^{j\omega t}\hat{z}$ (the sign convention is chosen to be consistent with COMSOL simulation)  with frequency \(f = \omega/2\pi\). 
As elaborated in Methods, the field distribution inside the slab is nonuniform but symmetric with respect to the $y=0$ axis.
The terminal potential difference across $L$ is obtained by integrating the $z$-directed electric field at $y = d$, which yields
\begin{equation}
    U_{\text{bulk}} = \hl{\frac{I\kappa L}{2W\eta(\omega)}\cot(\kappa d)}.
    \label{eq:U_bulk}
\end{equation}
\hl{Here, $\eta(\omega)=\sigma_{\mathrm{D}}(\omega)+j\omega\epsilon_0\epsilon_{\mathrm{b}}(\omega)$ and $\kappa=\left[-j\mu\omega\eta(\omega)\right]^{1/2}$, where $\epsilon_{\mathrm{b}}(\omega)$ is the frequency-dependent dielectric response.\cite{Ashkenov2003}} \hl{For the Al--ZnO calculations in Figs.~1 and 6, the frequency-dependent ZnO dielectric response $\epsilon_{\mathrm{b,ZnO}}(\omega)$ described in Supplementary Material, Sec.~S1 is used\cite{Ashkenov2003}. As shown in Fig.~S1 of the Supplementary Material, using a frequency dependent $\epsilon_b(\omega)$ only slightly changes the values of the minimal contact resistance and the corresponding frequency at which it occurs when compared to the case of constant $\epsilon_b$. The frequency dependence of \(\epsilon_b\) is not necessary to capture this general abnormal phenomena of negative contact resistance for metal-semiconductor contacts at high frequency. Therefore, for all other semiconductor materials, the constant relative permittivity values listed in Table~I are used.}
The terminal impedance is $Z = U/I$, and the AC resistance is the real part of the impedance: $R_{\text{ac}} = \mathrm{Re}[Z]$. At high frequencies, the electrical conductivity becomes frequency dependent, and is described by the classical Drude model,\cite{mitra2023terahertz,kirley2015terahertz, Mitra2025THz2D} for frequency-dependent conductivity $\sigma_{\mathrm{D}}(\omega)=\sigma_{\mathrm{dc}}/(1+j\omega\tau)$, where $\sigma_{\mathrm{dc}}$ is the DC conductivity and $\tau$ is the electron relaxation time. This frequency dependence directly influences the field uniformity over the cross section of the conductor. 
The confinement of the current near the surface is characterized by skin depth $\delta=1/(\omega\sqrt{\mu\epsilon}){[(\sqrt{1+(\sigma/(\epsilon\omega))^2}-1)/2]}^{-1/2}$, and for a good conductor ($\sigma \gg \epsilon\omega$) at low frequency ($f<{10}^{10}$ Hz), this becomes $\delta=\sqrt{2/\omega\sigma\mu}$.
In computing the AC bulk resistance in the subsequent discussion, we assume a relative permeability of unity for all materials \cite{Johnson1972-fn}, with other relevant parameters summarized in Table \ref{table:1}.

\begin{table*}
\caption{\label{table:1}Electrical properties of the materials used for the AC contact resistance study.}
\begin{ruledtabular}
\begin{tabular}{cccc}
Materials
& \parbox[t]{3.8cm}{\centering DC Conductivity, $\mathbf{\sigma}_{\mathbf{dc}}$ (S/m)}
& \parbox[t]{4cm}{\centering Relative permittivity, $\mathbf{\epsilon}_\mathrm{r}$ }
& \parbox[t]{5cm}{\centering Electron Relaxation time, $\mathbf{\tau}$(fs)}
\\\hline
Cu \cite{ralls1976introduction,Smith1982-ve} & $5.85\times{10}^7$ & 1 [note]\footnote{Note: In this work the relative permittivity of metal is assumed 1 \cite{Capelli2016FEM,Pavelek2019,Johnson1972-fn}. \hl{Relative permittivity $\epsilon_r=1$ is used for metals, while the frequency-dependent response for ZnO is used only in Figs.~1 and 6 and their associated supplementary calculations; constant permittivities are used elsewhere.}} & 7.0
\\\hline
Au \cite{ralls1976introduction,Smith1982-ve} & $4.25\times{10}^7$ & 1 [note]$^{\text{a}}$ & 6.25
\\\hline
Al \cite{ralls1976introduction,Mendlowitz1960} & $3.80\times{10}^7$ & 1 [note]$^{\text{a}}$ & 1.2
\\\hline
Mo \cite{Ordal_85} & $1.88\times{10}^7$ & 1 [note]$^{\text{a}}$ & 13
\\\hline
Pt \cite{Tselin2024} & $9.62\times{10}^6$ & 1 [note]$^{\text{a}}$ & 14.3
\\\hline
a-Si \cite{Liang2024,Hosako2005,Tapia2011} & 1820 & 7.84 & 160
\\\hline
IGZO \cite{Yao2011,shur2023,Kamiya2009} & $1\times{10}^4$ & 16 & 4
\\\hline
ITO \cite{Sahoo2024,Minerbi2022} & $1.019\times{10}^5$ & 4.01 & 6
\\\hline
ZnO \cite{Zhang2010,Ashkenov2003} & $1.48\times{10}^3$ & 9.67 & 39.2
\\\hline
In$_2$O$_3$ \cite{Yuan2011,Bourlange2009} & $8\times{10}^4$ & 9 & 13.2
\end{tabular}
\end{ruledtabular}
\end{table*}

\subsection{Edge Contact}
Fig. \ref{fig:1}(c) illustrates an edge (lateral) contact formed by connecting two slabs of dissimilar materials (e.g., a good conductor and a semiconductor or oxide) at $z=0$, with the AC current flows in the $z$-direction. 
The AC potentials along the surface of slabs A and B (at $y=d$) are, respectively,  
\begin{equation} \label{eq:U_A} 
U_A=U_{bulk,A}-\sum_{n=1}^{\infty}\frac{A_n}{f_{1n}}\cos{\left(n\pi\right)}\left(e^{-L_1f_{1n}}-1\right),
\end{equation}
\begin{equation} \label{eq:U_B} 
U_B=U_{bulk,B}+\sum_{n=1}^{\infty}{A_n\frac{f_{1n}}{f_{2n}^2}}\cos{\left(n\pi\right)}\left(e^{-L_2f_{2n}}-1\right),
\end{equation} 
where \(U_{\mathrm{bulk}}\) is given in Eq.~\ref{eq:U_bulk},
\(f_{mn}=\sqrt{(n\pi/d)^2-\kappa_m^2}\), and
\hl{\(\kappa_m=[-j\mu_m\omega\eta_m(\omega)]^{1/2}\), with \(m=1,2\)}. The total impedance of the entire connected slabs is calculated by
\begin{equation} \label{eq:Z_total} 
Z_{total}=\left(U_A+U_B\right)/I,
\end{equation}
and the AC contact impedance is 
\begin{equation} \label{eq:Z_c} 
Z_c=Z_{total}-Z_{bulk,A}-Z_{bulk,B},
\end{equation} 
where \(Z_{bulk,A}\) and \(Z_{bulk,B}\) are calculated using Eq. \ref{eq:U_bulk}. The AC contact resistance is \(R_c=\text{Re}\left[Z_c\right]\). Note that in some semiconductor-contact studies, the edge contact resistance is instead defined following the transmission line method (TLM) as \(R_c^{\mathrm{TLM}}=\operatorname{Re}[Z_{\mathrm{total}}-Z_{\mathrm{bulk},B}]\), using which does not change the conclusion of the study, as discussed in Supplementary Material, Sec.~S6.\cite{Wollandt2025ReliabilityTLM}
In this model, we have calculated the AC contact resistance using the terminal impedance method 
(which considers terminal-to-terminal integration path \hl{along the slab surface}), which is different from the Ohmic power method \cite{antoulinakis2020theory} \hl{(see Supplementary Material, Tables~S1 and S5)}. Our model is two-dimensional that there is no variation along the width, a width-normalized contact resistance $R_cW$ will be considered. This is a common convention \cite{wang2019van,shen2021ultralow,Shi2024_ACSNano_IGZO_Contact} to facilitate comparison across different device geometries .

\begin{revision}The analysis in this section first assumes that the interface between the two dissimilar materials is a perfect Ohmic contact. Later in this section, the effect of a finite Schottky/interface impedance is modeled as an effective parallel RC circuit element.\end{revision} For an Ohmic contact without current crowding effect, the contact resistance is zero at low frequency which is the perfect DC contact resistance.
In this paper, we will show this Ohmic contact resistance can be reduced to be lower than its DC limit at THz frequency.


Fig. \ref{fig:1}(a) illustrates the schematic of the TFT, while Figs. \ref{fig:1}(b) and \ref{fig:1}(c) show the geometries used for the analytical models of bulk and AC contact resistance, respectively. Fig.~1(d) shows the calculated AC bulk resistance of aluminum (Al) and zinc-oxide (ZnO) as a function of frequency from 1~GHz to \hl{30~THz} for a fixed thickness of $2d=110$~nm, with $L=L_1=L_2=2d$ and width $W=50$~nm. 
Remarkably, ZnO, a wide-bandgap (3.2 eV \cite{Singh2024ZnO_2D_ACSNano}) semiconductor with lower conductivity and \hl{considering its frequency-dependent dielectric response}\cite{Ashkenov2003}, shows decreased bulk resistance in the terahertz range, indicating an increased contribution from the displacement current.

 Fig. \ref{fig:1}(e) presents the AC contact resistance of the Al--ZnO heterostructure\cite{Hossein-Babaei2024ContactZnO}, extracted from the real part of Eq. \ref{eq:Z_c}. 
 In this work, Fig. \ref{fig:1}(e) shows several interesting characteristics of the AC contact resistance \(R_c\) that warrant our attention. 
 At low frequencies, the AC contact resistance between Al and ZnO is zero. This is due to the large skin depth associated with low frequencies, which ensures a uniform distribution of the fields and recovers the known DC contact resistance properties \cite{zhang2010scaling,zhang2014exact}. In this limit, it is expected to be zero contact resistance as both slabs have the same thickness $2d$. As the frequency increases, displacement and conduction currents coexist with distinct phase relationships. The influence of this interaction on the interface impedance results in complex AC contact resistance behavior, including an enhanced negative AC contact resistance where the total resistance of the contact junction is less than the sum of resistance of the individual contact materials (i.e. Al and ZnO here) that emerges in the terahertz range, with the minimum $R_c^{\min}$, occurring near 10~THz. 
 Current crowding effect can also explain this minimal contact resistance, as discussed in Supplementary Material, Sec. S2. \hl{Again, the frequency dependence of \(\epsilon_b\) is not necessary to capture this general abnormal phenomena of negative contact resistance for metal-semiconductor contacts at high frequency, as shown in Fig. S1 of the Supplementary Material.}

Fig. \ref{fig:1}(d),(e) show a good consistency between the analytical model (solid lines) and the COMSOL simulations (markers), \hl{confirming the numerical implementation.} This negative AC contact resistance shows a unique feature of the high-frequency transport characteristics of metal–semiconductor heterostructures.
As discussed later on, a number of factors can influence the magnitude and position of the $R_c^{\min}$, including the geometry of the device (its thickness and lateral dimensions), as well as the electrical properties of the materials used (their conductivity, permittivity, and carrier relaxation times).

\begin{figure*}
\centering
\includegraphics[width=1.0\linewidth]{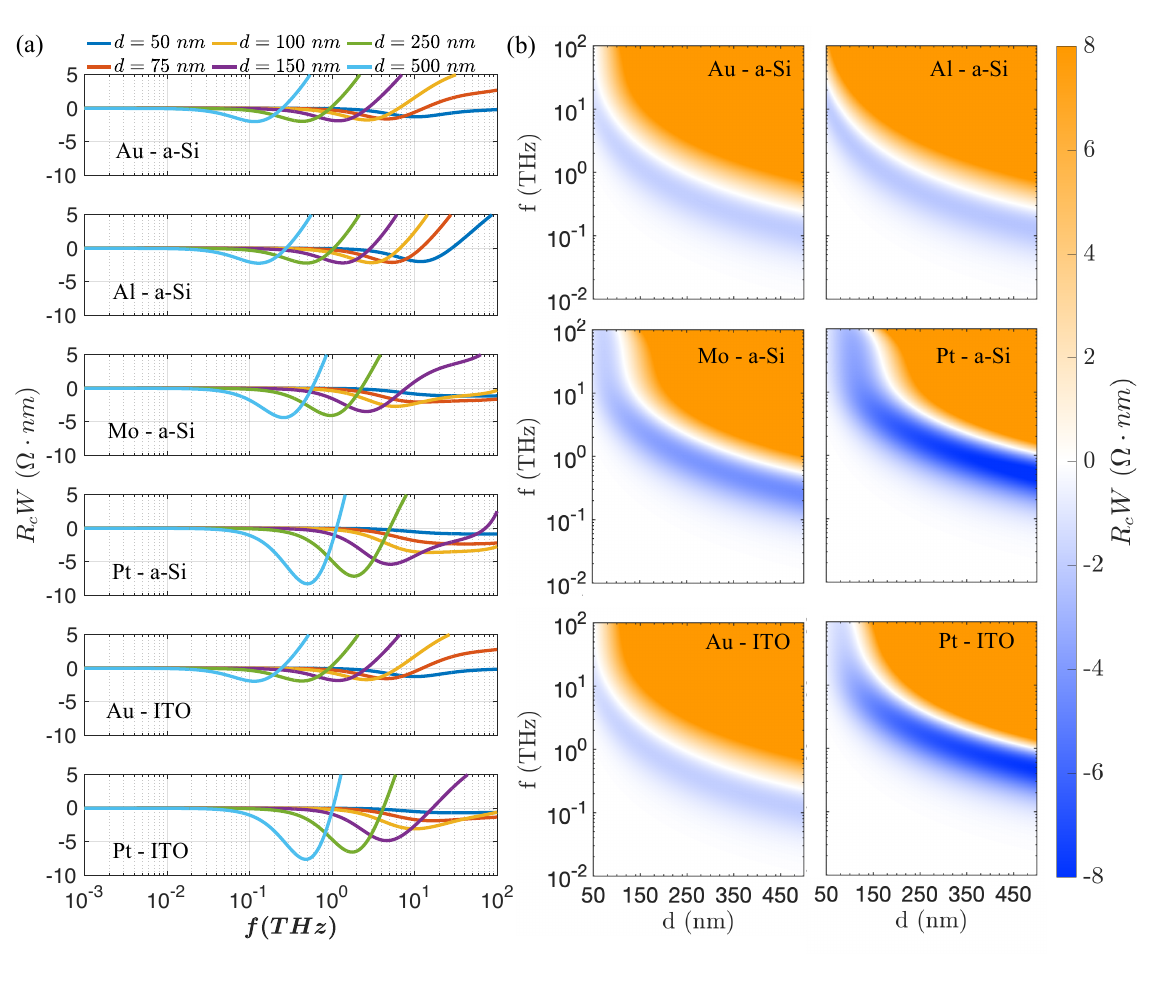}
\caption{(a) Frequency-dependent contact resistance $R_c$ for metal--semiconductor heterostructures
(Au--a-Si, Al--a-Si, Mo--a-Si, Pt--a-Si, Au--ITO, Pt--ITO) at different film thicknesses
$2d = 100,150,200,300,500,1000$~nm.
(b) Contour plots of $R_c$ as a function of frequency and half-thickness $d$
for these heterostructures.
The metal and semiconductor lengths are $L_1=L_2=500\ \mathrm{nm}$, and all properties
of the materials are specified in Table I.}
\label{fig:2}
\end{figure*}

\begin{figure*}
\centering
\includegraphics[width=1.0\linewidth]{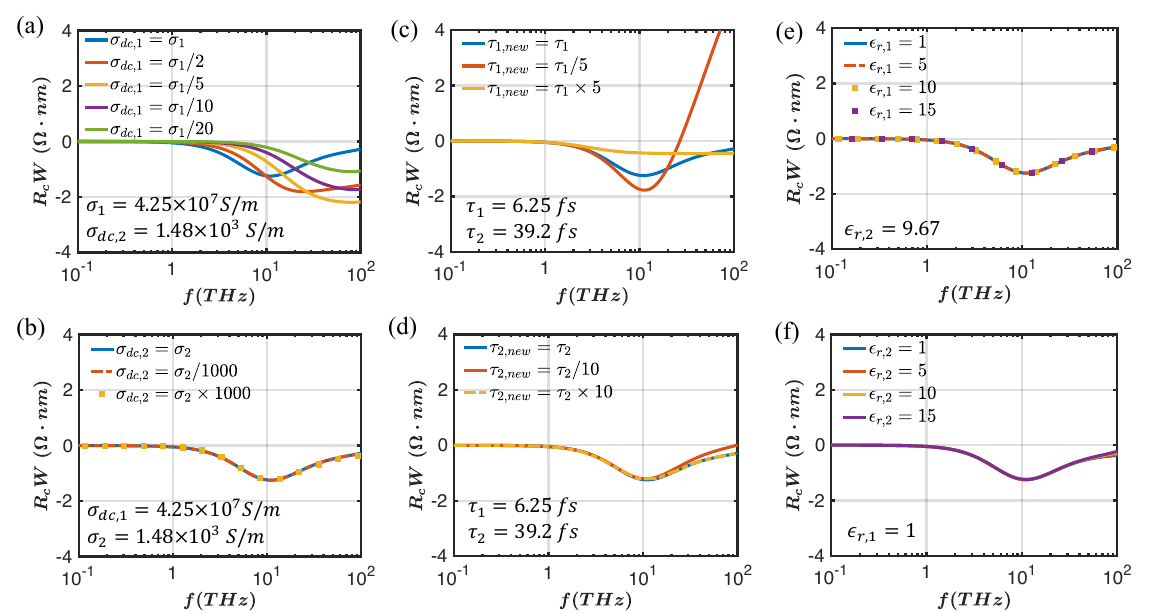} 
\caption{
Materials dependence of the AC edge contact resistance $R_c$.
All cases share identical geometry ($L=50$~nm, $2d=100$~nm); only the material parameters are varied. 
(a,b) Effects of varying the dc conductivities of the metal and semiconductor (see Table~S2).  
(c,d) Effects of varying the electron relaxation times of the metal and semiconductor (see Table~S3).  
(e,f) Effects of varying the relative permittivities of the metal and semiconductor (see Table~S4).  
Only the material parameters indicated in each panel are changed; all other parameters remain fixed.
}
\label{fig:3}
\end{figure*}

Fig.~\ref{fig:2} summarizes the AC contact resistance for four types of metals (namely gold [Au], aluminum [Al], molybdenum [Mo], and platinum [Pt]) on an amorphous silicon [a-Si] substrate and an indium-tin oxide [ITO] substrate. 
The AC contact resistance $R_c$ was calculated from the real part of Eq.~\ref{eq:Z_c} at frequencies from 1 GHz to 100 THz, while the thin-film half-thicknesses $d$ from 50 nm to 500 nm. The corresponding metal (Au, Al, Mo, Pt) and semiconductor (a-Si, ITO) AC bulk resistances are provided in Supplementary Material, Sec. S3. 
Here, for high-conductivity metals like Au ($\sigma_{\mathrm{dc}} = 4.25\times10^{7}$~S/m) or Al ($\sigma_{\mathrm{dc}} = 3.8\times10^{7}$~S/m), the negative $R_c$ magnitude is lower, while for lower-conductivity metals like Mo ($\sigma_{\mathrm{dc}} = 1.88\times10^{7}$~S/m) or Pt ($\sigma_{\mathrm{dc}} = 9.62\times10^{6}$~S/m), the negative $R_c$ magnitude becomes higher. 

The frequency-dependent plots in Fig.~\ref{fig:2}(a) show how $R_c$ evolves as the TFT becomes thicker. Fig.~2(a),(b) show that the minimum contact resistance $R_c^{\min}$ shifts to lower frequencies with increasing half-thickness $d$. Metals with lower-conductivity (e.g., Mo, Pt) exhibits a larger magnitude of $R_c^{\min}$ than higher-conductive metals (e.g, Al, Au). The effect of electron relaxation time is also evident here; for example, due to the relatively smaller relaxation time of Al ($\tau = 1.2$~fs), the magnitude of negative $R_c$ for Al at smaller half-thickness does not change significantly, whereas all of the other metals (Au, Mo, Pt, etc., with higher relaxation times than Al) do. This effect of material electrical properties is explored further in Fig.~3. The contour maps in Fig.~\ref{fig:2}b further highlight how both frequency and contact half-thickness influence the magnitude and location of the minimum $R_c$. Therefore, by selecting the appropriate thickness and material properties, one can find a range of frequencies where effective $R_c$ is minimized. Finally, our results suggest that high frequency behavior of AC contact resistance is based on the interplay between metal conductivity, semiconductor properties and film thickness. Thus, the contour maps are a useful guide for selecting suitable materials or geometry for THz devices based on our model of metal-semiconductor contacts.

Figs.  \ref{fig:3}(a) and \ref{fig:3}(b) show the effect of varying the dc conductivities of the metal and the semiconductor, respectively, with the corresponding material parameters presented in Table S2. Fig.~3(a) shows that variations in the metal conductivity change the magnitude of the negative $R_c$ and shifts its peak frequency. In contrast, Fig.~3(b) shows that changing the semiconductor conductivity results in only small variations in $R_c$. Therefore, the highly conductive metal dominates in determining the AC contact resistance. Fig.~\ref{fig:3}(c) and \ref{fig:3}(d) present the influence of the electron relaxation times of the metal and semiconductor (see Table S3). Shorter relaxation times of metals show larger magnitude of the negative $R_c$ with a narrower bandwidth, whereas longer relaxation times reduce the peak magnitude and extend the negative $R_c$ frequency range. Conversely, semiconductor electron relaxation times show little effect on $R_c$ due to the very low electron transport rates of semiconductors compared to metal. Figs.~\ref{fig:3}(e) and \ref{fig:3}(f) show the effect of the relative permittivities of the metal and semiconductor, with material sets given in Table S4. Figs. \ref{fig:3}(e) and \ref{fig:3}(f) also show that metal permittivity has negligible effects on $R_c$, while increasing the semiconductor permittivity reduces the frequency range over which $R_c$ is negative. The peak magnitude of the negative $R_c$ remains unchanged because the dc conductivity and electron relaxation time are  fixed. \begin{revision}
The material properties in Table~I were collected from different literature sources and represent different samples and measurement conditions. The combined effects of variations in these properties on the optimum frequency and minimum contact resistance are described in Supplementary Material, Sec.~S5.
\end{revision}

\begin{figure*}
\centering
\includegraphics[width=1\linewidth]{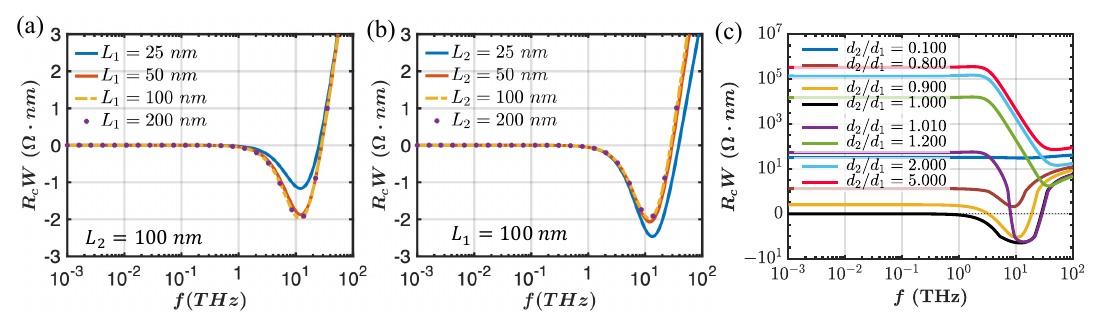}
\caption{
Geometrical effects on the AC edge contact resistance $R_c W$ for Al--ZnO interfaces.  
(a) Effect of varying the metal length $L_1$ while keeping the semiconductor length fixed,  
(b) effect of the semiconductor length $L_2$, and  
(c) effect of the thickness ratio, $d_2/d_1 \in \{0.1,\,0.8,\,0.9,\,1.0,\,1.01,\,1.2,\,2,\,5\}$.
In all cases, the interface is Al--ZnO with $d_1 = d_2 = 50$~nm and $L_1 = L_2 = 2d_1$ unless otherwise varied. The properties of the materials are specified in Table I.}
\label{fig:4}
\end{figure*}

Fig.~\ref{fig:4} shows there are significant effects on the contact resistance as the lengths of both the high conductivity metal and the low conductivity semiconductor vary when the lengths ($L_1$ and $L_2$) are less than roughly half of the thickness of the layers ($d$). This is due to crowding of current near the end of the metal, along with limited penetration of the electric field into the semiconductor, resulting in a much different AC response in this portion of the curve compared to the portion where $L \gtrsim 2d$. In this region, our analytical model closely agrees with the COMSOL results shown in Fig.~1(e). Fig.~\ref{fig:4}(c) shows the effect of different layer thicknesses using thickness ratios $d_2/d_1$ ranging from \begin{revision}{0.1 to 5}\end{revision} calculated using COMSOL. Small thickness asymmetry ($d_2/d_1 \approx 0.9$--$1.01$) leads to only minor changes in the contact resistance near the negative magnitude region. 
\begin{revision}
For stronger thickness asymmetry ($d_2/d_1<0.9$ or $d_2/d_1>1.2$), the contact resistance increases at both low and high frequencies and the negative contact-resistance region is suppressed, 
more strongly when the semiconductor is thicker than the metal ($d_2/d_1>1$).
\end{revision}

\begin{revision}
We next consider how a finite Schottky/interface barrier modifies the AC edge-contact resistance. In practical metal--oxide or metal--amorphous-semiconductor contacts, doping, work-function mismatch, interface states, and Fermi-level pinning can produce a finite Schottky-like barrier or depletion region, which adds a small-signal impedance at the interface~\cite{Brillson2011ZnO,banerjee2020reducing,Jeong2024IGZOContact}. The nonideal interface is modeled as an \hl{effective} parallel small-signal resistance and capacitance per unit area,
\begin{equation}
Z_{\mathrm{B}}'(\omega)
=
\left[
\frac{1}{R_{\mathrm{B}}'}
+
j\omega C_{\mathrm{B}}'
\right]^{-1}
=
\frac{R_{\mathrm{B}}'}
{1+j\omega R_{\mathrm{B}}'C_{\mathrm{B}}'}.
\label{eq:ZB}
\end{equation}
Here, \(R_{\mathrm{B}}'\) is the differential interface resistance-area product in \(\Omega\cdot\mathrm{m^2}\), and \(C_{\mathrm{B}}'\approx\epsilon_0\epsilon_{\mathrm{B}}/w_{\mathrm{B}}\) is the depletion/interface capacitance per unit area in \(\mathrm{F/m^2}\), where \(\epsilon_{\mathrm{B}}\) and \(w_{\mathrm{B}}\) are the effective relative permittivity and width of the barrier region, respectively. \hl{Both \(R_{\mathrm{B}}'\) and \(C_{\mathrm{B}}'\) are treated as effective frequency-independent parameters.} The present model does not explicitly solve microscopic tunneling, thermionic emission, or thermionic-field emission.

The finite interface impedance introduces a local voltage drop across the contact while maintaining continuity of the normal total-current density. The fields in materials A and B are described by two independent modal coefficients \(a_n\) and \(b_n\), respectively. The complete field formulation and the derivation of these coefficients are given in Sec.~\ref{app:finite_barrier}.

The AC potentials along the surfaces of slabs A and B at \(y=d\) are, respectively,
\begin{equation}
U_A
=
U_{\mathrm{bulk},A}
-
\sum_{n=1}^{\infty}
\frac{a_n}{f_{1n}}
\cos(n\pi)
\left(
e^{-L_1f_{1n}}-1
\right),
\label{eq:U_A_B}
\end{equation}
and
\begin{equation}
U_B
=
U_{\mathrm{bulk},B}
-
\sum_{n=1}^{\infty}
\frac{b_n}{f_{2n}}
\cos(n\pi)
\left(
e^{-L_2f_{2n}}-1
\right).
\label{eq:U_B_B}
\end{equation}

The total impedance of the finite-barrier contact is calculated as \(
Z_{\mathrm{total}}^{(\mathrm{B})}
=(U_A+U_{\mathrm{int}}+U_B)/I\).
Therefore, the finite-barrier contact impedance and AC contact resistance are
\begin{equation}
Z_c
=
Z_{\mathrm{total}}^{(\mathrm{B})}
-
Z_{\mathrm{bulk},A}
-
Z_{\mathrm{bulk},B},
\qquad
R_c
=
\mathrm{Re}\!\left[
Z_c
\right].
\label{eq:Zc_B}
\end{equation}

For a simple estimate, if the interface current density is approximated as uniform over the contact thickness, the additional width-normalized resistance due to the finite interface is
\begin{equation}
\Delta R_cW
\approx
\frac{R_{\mathrm{B}}'}
{2d\left[
1+\left(
\omega R_{\mathrm{B}}'C_{\mathrm{B}}'
\right)^2
\right]}.
\label{eq:DeltaRcW}
\end{equation}
This shows that \(R_{\mathrm{B}}'\) \hl{modifies} the contact-resistance curve, while \(C_{\mathrm{B}}'\) reduces the finite-barrier contribution at high frequency. The interface transition frequency is
\begin{equation}
f_{\mathrm{B}}
=
\frac{1}
{2\pi R_{\mathrm{B}}'C_{\mathrm{B}}'}.
\label{eq:fB}
\end{equation}
For \(f\ll f_{\mathrm{B}}\), the capacitive branch has a large impedance, so the interface behaves mainly as a resistor and \(\Delta R_cW\approx R_{\mathrm{B}}'/(2d)\). For \(f\gg f_{\mathrm{B}}\), the capacitive branch bypasses the barrier resistance, and the finite-barrier contribution decreases as \(\Delta R_cW\approx 1/2dR_{\mathrm{B}}'\omega^2C_{\mathrm{B}}'^2\).

\begin{figure}
\centering
\includegraphics[width=1.0\linewidth]{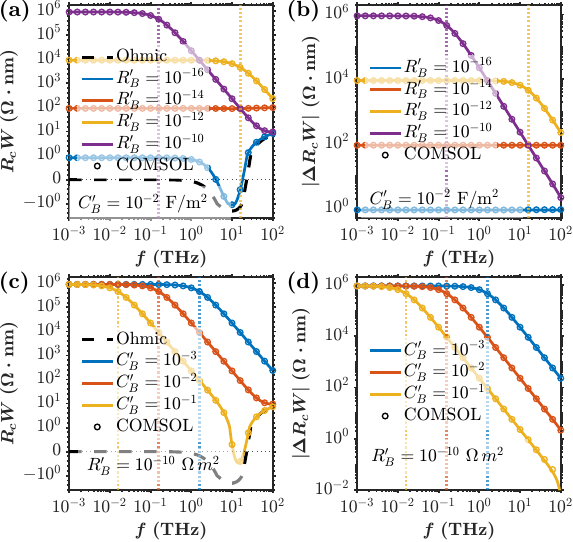}
\caption{Effect of finite Schottky/interface barrier on the AC edge-contact resistance of the Al--ZnO interface. (a) Calculated \(R_cW\) as a function of frequency for different interface resistance-area products \(R_{\mathrm{B}}'\) at fixed \(C_{\mathrm{B}}'=10^{-2}~\mathrm{F/m^2}\), together with the ideal Ohmic-contact result. (b) Corresponding magnitude of the finite-barrier contribution, \(|\Delta R_cW|\), for the same \(R_{\mathrm{B}}'\) values and fixed \(C_{\mathrm{B}}'=10^{-2}~\mathrm{F/m^2}\). (c) Calculated \(R_cW\) as a function of frequency for different interface capacitances \(C_{\mathrm{B}}'\) at fixed \(R_{\mathrm{B}}'=10^{-10}~\Omega\cdot\mathrm{m^2}\), together with the ideal Ohmic-contact result. (d) Corresponding magnitude of the finite-barrier contribution, \(|\Delta R_cW|\), for the same \(C_{\mathrm{B}}'\) values and fixed \(R_{\mathrm{B}}'=10^{-10}~\Omega\cdot\mathrm{m^2}\). The colored dotted vertical lines indicate the interface transition frequency \(f_{\mathrm{B}}=1/(2\pi R_{\mathrm{B}}'C_{\mathrm{B}}')\). Solid lines are the analytical calculation, and circle markers are COMSOL simulation results.}
\label{fig:5}
\end{figure}

Reported specific contact resistivities of Metal/ZnO contacts vary with metal choice, annealing, doping, and interface chemistry~\cite{Semple2016SmallZnO,Georgiadou2020ZnOSchottky}. For example, annealed Ti/Al contacts on undoped ZnO showed a specific contact resistivity as low as \(9.0\times10^{-7}~\Omega\cdot\mathrm{cm^2}\), while as-deposited Al/Pt contacts on \(n\)-type ZnO:Al showed \(1.2\times10^{-5}~\Omega\cdot\mathrm{cm^2}\), corresponding to \(9.0\times10^{-11}\) and \(1.2\times10^{-9}~\Omega\cdot\mathrm{m^2}\), respectively~\cite{Kim2002TiAlZnO,Kim2003AlPtZnO}. The capacitance range is estimated from \(C_{\mathrm{B}}'\approx\epsilon_0\epsilon_{\mathrm{B}}/w_{\mathrm{B}}\). For ZnO with \(\epsilon_{\mathrm{B}}\approx9.67\) \hl{only for an order-of-magnitude estimate}, \(C_{\mathrm{B}}'=10^{-3}\), \(10^{-2}\), and \(10^{-1}~\mathrm{F/m^2}\) correspond to effective widths of about \(100\), \(10\), and \(1~\mathrm{nm}\). Such effective widths are order-of-magnitude estimates for thin depletion/interface capacitance regions, rather than directly measured depletion widths. They are consistent with the nanometer-scale dimensions and capacitance-based analysis used in high-frequency ZnO Schottky nanodiodes~\cite{Semple2016ZnOSchottky,Semple2016SmallZnO,Georgiadou2020ZnOSchottky}.

Fig.~\ref{fig:5} shows how a finite Schottky/interface impedance modifies the Al--ZnO edge,  with COMSOL results validating our surface-impedance model. 
In Fig.~\ref{fig:5}(a), \(R_cW\) is plotted for different \(R_{\mathrm{B}}'\) at fixed \(C_{\mathrm{B}}'=10^{-2}~\mathrm{F/m^2}\). \hl{For $f<f_{\mathrm{B}}$,} increasing \(R_{\mathrm{B}}'\) adds a positive interfacial \hl{contribution} that shifts \(R_cW\) upward. Therefore, small \(R_{\mathrm{B}}'\) only weakly perturbs the ideal Ohmic result, whereas sufficiently large \(R_{\mathrm{B}}'\) masks the negative-\(R_c\) minimum.
Fig.~\ref{fig:5}(b) shows the corresponding finite-barrier contribution,
\(
|\Delta R_cW|
=
\left|
R_c^{(\mathrm{Barrier})}W
-
R_c^{(\mathrm{Ohmic})}W
\right|.
\)
The colored dotted vertical lines mark the interface transition frequency \(f_{\mathrm{B}}\). For \(f<f_{\mathrm{B}}\), the interface behaves mainly resistively, and the finite-barrier contribution is approximately \(R_{\mathrm{B}}'/(2d)\). For \(f>f_{\mathrm{B}}\), the interface capacitance shunts the barrier resistance (as \(\Delta R_cW\approx 1/2dR_{\mathrm{B}}'\omega^2C_{\mathrm{B}}'^2\)), so \(|\Delta R_cW|\) decreases with frequency. This explains the flat low-frequency region and the drop at high frequency in Fig.~\ref{fig:5}(b).

\begin{figure*}
\centering
\includegraphics[width=1\linewidth]{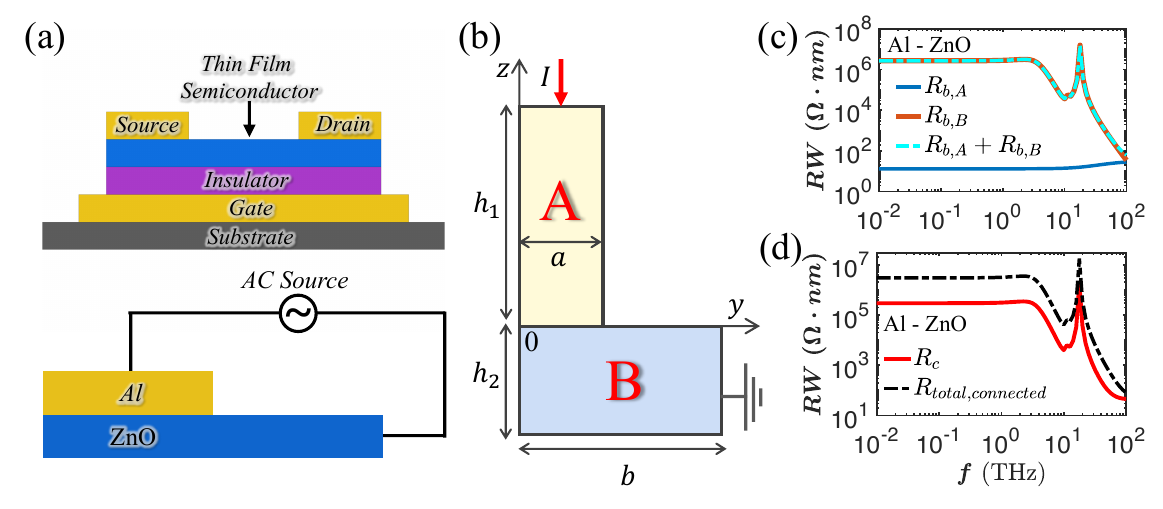}
\caption{%
(a) Schematic of a thin-film transistor illustrating a vertical metal–semiconductor contact. 
(b) Geometry of two vertically stacked Cartesian slabs: material A with thickness $h_1$ and in-plane length $a$ along $y$, and material B with thickness $h_2$ and in-plane length $b$; both have width $W$ (out of plane). 
(c) Frequency-dependent resistances (1~GHz–100~THz) computed with COMSOL for an Al–ZnO stack with $a=50\,\mathrm{nm}$, $b=150\,\mathrm{nm}$, $h_1=25\,\mathrm{nm}$, and  $h_2=25\,\mathrm{nm}$: bulk resistances of A and B, their sum $R_{b,A}+R_{b,B}$ when considered separately. (d) The total resistance $R_{\mathrm{total, connected}}$ when both metal and semiconductor connected vertically, and the extracted contact resistance $R_c$ considering Ohmic contact. For material B, the bulk calculation uses an effective length $b-a$ for consistency with normal practice in the thin-film model in Ref.~\cite{zhang2014exact, Wollandt2025ReliabilityTLM}. \hl{ZnO uses the frequency dependent $\epsilon_{\mathrm{b}}(\omega)$ from Sec. S1; other parameters are from Table~I.}
}
\label{fig:fig_vertical}
\end{figure*}

Fig.~\ref{fig:5}(c) varies \(C_{\mathrm{B}}'\) at fixed \(R_{\mathrm{B}}'=10^{-10}~\Omega\cdot\mathrm{m^2}\). 
A larger \(C_{\mathrm{B}}'\) lowers the \(f_{\mathrm{B}}\) (Eq. \ref{eq:fB}), shunting barrier resistance at lower frequency and moving the response back towards the ideal Ohmic-contact curve.
Fig.~\ref{fig:5}(d) shows corresponding faster reduction of \(|\Delta R_cW|\) with increasing \(C_{\mathrm{B}}'\) in the THz range, 
consistent with the high-frequency scaling
\(
\Delta R_cW
\propto
1/(\omega^2R_{\mathrm{B}}'C_{\mathrm{B}}'^2).
\)
Therefore, \(R_{\mathrm{B}}'\) defines the plateau in the low frequencies and \(f_{\mathrm{B}}\) marks the transition point where \(|\Delta R_cW|\) starts to fall as $\omega^{-2}$.
Beyond \(f_{\mathrm{B}}\), increasing either \(R_{\mathrm{B}}'\) or \(C_{\mathrm{B}}'\) reduces \(|\Delta R_cW|\).
In general, Fig.~\ref{fig:5} shows that a finite Schottky/interface impedance adds a positive RC-type interfacial contribution but does not alter the physical origin of the negative AC contact resistance. When \(R_{\mathrm{B}}'\) is small or \(C_{\mathrm{B}}'\) is large, this contribution is weak or strongly shunted, and the negative-\(R_c\) window remains observable. In contrast, if \(R_{\mathrm{B}}'\) is large and \(C_{\mathrm{B}}'\) is not appreciable, the barrier contribution can become dominant and the negative-\(R_c\) region disappears.
\end{revision}

\subsection{Vertical Contact}
For vertically connected thin film transistors, keeping track of the equations can quickly become complex, and a general numerical simulation tool such as COMSOL (as cross-validated against our theory in lateral contacts above) is employed for such more complex configurations.
Similar to the approach used for lateral contacts, the total and bulk resistances were extracted using frequency-domain COMSOL simulations, as described in the Methods section. Fig. \ref{fig:fig_vertical}(a) schematically depicts a thin-film transistor where the metal layer forms a vertical contact with the semiconductor channel. Fig. \ref{fig:fig_vertical}(b) defines the corresponding simplified two-slab model used in the simulation, where material~A (metal) and material~B (semiconductor) are stacked vertically with respective thicknesses $h_1$ and $h_2$, and lateral dimensions $a$ and $b$. Fig. \ref{fig:fig_vertical}(c) presents the individual bulk resistances of materials~A and~B, their sum $R_{b,A} + R_{b,B}$, and Fig. \ref{fig:fig_vertical} (d) represents the frequency-dependent total resistance $R_{\mathrm{total,connected}}$ and the extracted contact resistance $R_c$ for an Al–ZnO stack with $a=50$~nm, $b=150$~nm, $h_1=25$~nm, $h_2=25$~nm, and $W=50$~nm. The bulk resistance of ZnO was computed using an effective length $(b-a)$ and the contact resistance as $R_c=R_{total, connected}-R_{b,B}$ to maintain consistency with the thin-film model described by Zhang \textit{et~al.}~\cite{zhang2014exact} and Wollandt \textit{et~al.}~\cite{Wollandt2025ReliabilityTLM}. From Fig. \ref{fig:fig_vertical}(d), it is observed that the total AC resistance of the thin-film decreases with increasing frequency. 
The low-frequency region (up to 3 THz) behaves similarly to the DC case, in which the contact resistance depends on the device geometry (parameters $a$, $b$, $h_1$, and $h_2$) and electrical properties of the material  \cite{zhang2010scaling, Zhang2011_JAP_ThinFilmContact}. 
For this vertical contact, the total and conduction current flow patterns together with the \hl{material-loss density, $Q_{\mathrm{loss}}=Q_{\mathrm{cond}}+Q_{\mathrm{pol}}$,} are shown in Fig.~S6 for different frequencies. We also note that the vertical-contact $R_c$ shows very weak dependence on $a$, $b$, $h_1$, and $h_2$, consistent with ref. \cite{Zhang2011_JAP_ThinFilmContact}, since significant variation occurs only when $a/h_2<1$ and $\rho_1/\rho_2>1$, conditions not satisfied here because $\sigma_1/\sigma_2>1$.
These results highlight a new design strategy for optimizing thin-film transistors operating in the terahertz frequency range, enabling low-power semiconductor device design.

\section{\label{sec:level3}Conclusions}
In conclusion, this letter has presented a consistent model to calculate the AC contact resistance for metal–semiconductor contacts in thin‐film transistors (TFTs) (e.g., Al--ZnO, Al--IGZO, Cu--ITO etc.) in either edge (lateral) contact or top/bottom (vertical) configurations. It is found that there is an operating regime in the THz frequency range where the AC contact resistance of the source/drain contacts can become negative or near to zero, yielding values lower than the DC limit. The operating conditions, such as the contact length, and semiconductor (channel) thickness, are studied to determine the occurrence of this negative AC contact resistance in TFT geometries with edge contact or very low resistance in top/bottom contact. \hl{It is important to note that the frequency dependence of the dielectric response \(\epsilon_b\) is not necessary to capture this general abnormal phenomena of negative contact resistance for metal-semiconductor
contacts at high frequency.} This model provides a valuable tool for the development of low‐power TFT electronics, particularly at high frequencies toward the THz regime where contact resistance can be minimized to improve energy efficiency and reliability (minimize heating). 

For simplicity, our model treats the interface as either a perfect Ohmic contact or, more generally, an effective RC surface impedance; microscopic charge injection is not solved explicitly. Extensions tailored to specific applications are possible by incorporating an appropriate charge
injection model \cite{Ang2018-mo,Xiong2025APLED,Ang2023POP,Ang2016PRAp}, as has been investigated for DC contact resistance \cite{banerjee2020reducing}. 
This low AC contact resistance compared to the DC value can also be actively tuned by applying a gate or bias voltage to modulate the carrier concentration or conductivity of suitable channel materials (such as IGZO, ZnO, ITO, or a-Si), enabling transitions between insulating and metallic states (metal–insulator transition) and thus dynamic control over the AC contact impedance. 
Furthermore, recent exact DC field solutions for vertical contacts in anisotropic layered materials \cite{Faisal2026AnisotropicContacts} motivate the development of an AC model for anisotropic layered materials by solving the anisotropic Helmholtz equation in the THz regime. \hl{The present model also identifies several directions for future work. Further experimental validation, full three-dimensional modeling including the exterior domains, and microscopic Schottky transport will strengthen the framework.
Gate-controlled transport and transistor performance metrics, including transconductance, current gain, and cutoff frequency, also remain important for future study.}
As low contact resistance is always desired for devices based on 2D/3D materials, we believe that this model will be broadly useful for a wide range of emerging applications such as memristors \cite{Wang2018-yd}, van der Waals heterostructures (vdWH) \cite{Liang2020-ar}, silicon–graphene diodes \cite{Chen2011-po}, low-dimensional thermoelectric materials \cite{Dresselhaus1999-pj}, polaritonic devices in vdWH \cite{Guo2023-ah}, optical plasmonics in vdWH \cite{Guo2020-ir}, and next-generation THz optoelectronic systems.

\section{Methods}

\subsection{AC Electric Field in a Slab}
The electric field ($\mathbf{E}$) inside the slab is obtained by solving Maxwell’s wave equation in a conducting medium. Applying the symmetry condition $E(-y)=E(y)$ at $y=0$, the solution gives a cosine profile across the thickness of the slab (Fig. 1(b)). The resulting distribution is

\begin{equation}
\mathbf{E}_{\text{bulk}}
=
\frac{I\kappa\cos(\kappa y)}
{2W\eta(\omega)\sin(\kappa d)}
\,\hat{z}.
\label{eq:E_bulk}
\end{equation}

And the terminal potential $U_{\text{bulk}}$ (eq \ref{eq:U_bulk}) is obtained by integrating the electric field along $z$.

\subsection{Ideal Ohmic Edge-Contact}
For an AC contact composed of two dissimilar materials (e.g., a good conductor and a semiconductor) connected at \(z = 0\), the AC current in the \(z\)-direction is shown schematically in Fig. \ref{fig:1}(c). 

The AC current flow and the tangential electric field must be continuous at \(z=0\), subject to the following boundary conditions:
\hl{
\begin{equation}
\eta_1(\omega)E_{z,A}
=
\eta_2(\omega)E_{z,B},
\qquad |y|<d .
\label{e:BC_1}
\end{equation}
}
\begin{equation} \label{e:BC_2} 
E_{y,A}=E_{y,B}, \qquad \left|y\right|<d.
\end{equation}

\hl{In the analytical model, the exterior vacuum and dielectric domains are omitted, and a zero-normal-electric-field boundary condition is imposed at the outer slab surfaces. The effect of including the exterior domains is examined in Supplementary Material, Sec.~S8. The full exterior-domain solution agrees closely with our analytical model at low frequencies, while the deviation becomes more noticeable above approximately \(30\) THz for the cases examined.} The electric field components in slab A with conductivity \(\sigma=\sigma_1\) and permittivity \(\epsilon_1\) are solved from Maxwell’s equations as
\begin{equation} \label{e:E_z_A} 
E_{z,A}=E_{bulk,A}+\sum_{n=1}^{\infty}A_n\cos\!\left(\frac{n\pi}{d}y\right)e^{zf_{1n}},
\end{equation} 
\begin{equation} \label{e:E_y_A} 
E_{y,A}=-\sum_{n=1}^{\infty}\frac{A_nf_{1n}}{\tfrac{n\pi}{d}}\sin\!\left(\frac{n\pi}{d}y\right)e^{zf_{1n}}.
\end{equation} 
Similarly, the fields in slab B with conductivity \(\sigma=\sigma_2\) and permittivity \(\epsilon_2\) are
\begin{equation} \label{e:E_z_B} 
E_{z,B}=E_{bulk,B}-\sum_{n=1}^{\infty}\frac{A_nf_{1n}}{f_{2n}}\cos\!\left(\frac{n\pi}{d}y\right)e^{-zf_{2n}},
\end{equation} 
\begin{equation} \label{e:E_y_B} 
E_{y,B}=-\sum_{n=1}^{\infty}\frac{A_nf_{1n}}{\tfrac{n\pi}{d}}\sin\!\left(\frac{n\pi}{d}y\right)e^{-zf_{2n}}.
\end{equation} 
The expansion coefficients \(A_n\) are given by
\[
A_n=
\frac{I}{dW\eta_1(\omega)}
\frac{C_n-D_n}
{1+\dfrac{\eta_2(\omega)}{\eta_1(\omega)}
\dfrac{\sqrt{(n\pi/d)^2-\kappa_1^2}}
{\sqrt{(n\pi/d)^2-\kappa_2^2}}}.
\]
where
\[
C_n=\frac{d^2\kappa_2^2\cos(n\pi)\sin(d\kappa_2)-dn\pi\kappa_2\cos(d\kappa_2)\sin(n\pi)}
{\sin(\kappa_2 d)\left(d^2\kappa_2^2-n^2\pi^2\right)}
\]
and 
\[
D_n=\frac{d^2\kappa_1^2\cos(n\pi)\sin(d\kappa_1)-dn\pi\kappa_1\cos(d\kappa_1)\sin(n\pi)}
{\sin(\kappa_1 d)\left(d^2\kappa_1^2-n^2\pi^2\right)}.
\]

The AC potential along the surface of slabs A and B (at $y=d$) is calculated by integrating eqs \ref{e:E_z_A} and \ref{e:E_z_B}, yielding the terminal potentials $U_A$ and $U_B$, as given in eqs \ref{eq:U_A} and \ref{eq:U_B}, respectively. In this model, we calculated the AC contact resistance using the terminal impedance method, which differs from the Ohmic power method\cite{antoulinakis2020theory}. Our model is two-dimensional that there was no variation in the x-direction, and its x-channel width W does not directly affect the AC contact resistance calculated by eq \ref{eq:Z_c}. 

\subsection{Finite-Barrier Edge-Contact}
\label{app:finite_barrier}
\begin{revision}
In the finite-barrier case, the normal total-current continuity condition
remains unchanged from Eq.~\ref{e:BC_1}. The tangential-field condition
is obtained by integrating Maxwell--Faraday's law across the barrier and
then taking the electrically thin-interface limit. Using
$U_{\mathrm{int}}(y)=Z_{\mathrm B}'(\omega)J_z(y)$ for a spatially
uniform interface impedance gives
\begin{equation}
E_{y,B}(0^+,y)-E_{y,A}(0^-,y)
=
Z_{\mathrm{B}}'(\omega)
\frac{\partial J_z(y)}{\partial y},
\qquad |y|<d.
\label{eq:app_BC_tangential}
\end{equation}

The electric field components in slab A with conductivity \(\sigma_1\) and permittivity \(\epsilon_1\) are solved from Maxwell’s equations as
\begin{equation}
E_{z,A}
=
E_{\mathrm{bulk},A}
+
\sum_{n=1}^{\infty}
a_n
\cos\left(\frac{n\pi}{d}y\right)
e^{zf_{1n}},
\label{eq:app_E_z_A}
\end{equation}
\begin{equation}
E_{y,A}
=
-
\sum_{n=1}^{\infty}
\frac{a_nf_{1n}}{\tfrac{n\pi}{d}}
\sin\left(\frac{n\pi}{d}y\right)
e^{zf_{1n}}.
\label{eq:app_E_y_A}
\end{equation}
Similarly, the electric field components in slab B with conductivity \(\sigma_2\) and permittivity \(\epsilon_2\) are
\begin{equation}
E_{z,B}
=
E_{\mathrm{bulk},B}
+
\sum_{n=1}^{\infty}
b_n
\cos\left(\frac{n\pi}{d}y\right)
e^{-zf_{2n}},
\label{eq:app_E_z_B}
\end{equation}
\begin{equation}
E_{y,B}
=
\sum_{n=1}^{\infty}
\frac{b_nf_{2n}}{\tfrac{n\pi}{d}}
\sin\left(\frac{n\pi}{d}y\right)
e^{-zf_{2n}}.
\label{eq:app_E_y_B}
\end{equation}
As the interface has a finite impedance, an additional interface voltage drop must be included. At the surface \(y=d\), the interface current density and voltage drop are respectively,
\begin{equation}
J_z(d)
=
\frac{I}{2dW}
+
\sum_{n=1}^{\infty}
\left[
\frac{I}{dW}D_n
+
\eta_1a_n
\right]
\cos(n\pi),
\label{eq:Jzd_B}
\end{equation}
\begin{equation}
U_{\mathrm{int}}
=
Z_{\mathrm{B}}'(\omega)
\left\{
\frac{I}{2dW}
+
\sum_{n=1}^{\infty}
\left[
\frac{I}{dW}D_n
+
\eta_1a_n
\right]
\cos(n\pi)
\right\}.
\label{eq:Uint_B}
\end{equation}
The two coefficients \(a_n\) and \(b_n\) are independent because the tangential electric field is not continuous across a finite interface impedance. The coefficients \(a_n\) and \(b_n\) are solved by applying boundary conditions Eqs.~\ref{e:BC_1} and \ref{eq:app_BC_tangential}, yielding
\begin{equation}
a_n
=
\frac{I}{dW}
\frac{
f_{2n}(C_n-D_n)
-
\eta_2Z_{\mathrm{B}}'k_n^2D_n
}
{
\eta_1f_{2n}
+
\eta_2f_{1n}
+
\eta_1\eta_2Z_{\mathrm{B}}'k_n^2
},
\label{eq:app_an}
\end{equation}
\begin{equation}
b_n
=
-
\frac{I}{dW}
\frac{
\eta_1Z_{\mathrm{B}}'k_n^2D_n
+
\left(
f_{1n}
+
Z_{\mathrm{B}}'k_n^2\eta_1
\right)(C_n-D_n)
}
{
\eta_1f_{2n}
+
\eta_2f_{1n}
+
\eta_1\eta_2Z_{\mathrm{B}}'k_n^2
}.
\label{eq:app_bn}
\end{equation}
\hl{Here, \(
\eta_m(\omega)
=
\sigma_{\mathrm{D},m}(\omega)
+j\omega\epsilon_0\epsilon_{\mathrm{b},m}(\omega)\), with \(m=1,2\), and $k_n=n\pi/d$.} The quantities \(f_{1n}\), \(f_{2n}\), \(\kappa_1\), \(\kappa_2\), \(C_n\), and \(D_n\) follow the definitions given for the ideal Ohmic edge-contact model.
These expressions recover the ideal Ohmic result when \(Z_{\mathrm{B}}'\rightarrow0\). In this limit, \(a_n\) becomes the original coefficient \(A_n\), and \(b_n\) becomes \(-(f_{1n}/f_{2n})A_n\).

The AC potential along the surface of slabs A and B (at $y=d$) is calculated by integrating Eqs \ref{eq:app_E_z_A} and \ref{eq:app_E_z_B}, yielding the terminal potentials $U_A$ and $U_B$, as given in eqs \ref{eq:U_A_B} and \ref{eq:U_B_B}, respectively. In this model, we calculated the AC contact resistance using the terminal impedance method, which differs from the Ohmic power method.\cite{antoulinakis2020theory} Our model is two-dimensional that there was no variation in the x-direction, and its x-channel width W does not directly affect the AC contact resistance calculated by Eq. \ref{eq:Zc_B}.
\end{revision}

\subsection{Numerical EM Simulations}

Numerical simulations of AC contact resistance were performed using the Magnetic and Electric Fields physics interface in the AC/DC Module of COMSOL Multiphysics. The electromagnetic field and current distributions were calculated using this module by solving Maxwell’s equations. Gauge fixing for the magnetic vector potential $\mathbf{A}$, based on the Coulomb gauge condition $\nabla \cdot \mathbf{A} = 0$, is necessary to ensure uniqueness of the solution \cite{34388,COMSOL_ACDC_2024}.

\hl{The same material responses are used in COMSOL, with frequency dependent $\epsilon_{\mathrm{b}}(\omega)$ for ZnO in Figs.~1 and 6 and Table~I permittivities otherwise.} All materials were treated as nonmagnetic. At the material interface, the normal current-density continuity condition follows Eq.~\ref{e:BC_1}. The tangential electric-field condition follows Eq.~\ref{e:BC_2} for an Ohmic contact and Eq.~\ref{eq:app_BC_tangential} when a Schottky barrier is present.

The electric field distributions $E_z(y,z)$ and $E_y(y,z)$ were extracted from the simulation results. For an applied AC current, the terminal potential difference was calculated using integration of the field over the length of the slab. The terminal impedance was then calculated as $Z = U/I$, and the AC contact resistance was calculated using the impedance definitions for the edge and vertical contacts described in Secs.~II\,A and II\,B, respectively.

\hl{A mesh convergence study using coarse, medium, and fine meshes was performed to confirm the accuracy of the COMSOL results (described in Supplementary Material, Sec.~S9).}

\section*{SUPPLEMENTARY MATERIAL}
See the supplementary material for \hl{frequency-dependent complex material response}, additional current-flow visualizations, frequency-dependent bulk resistance calculations for metals and semiconductors, detailed material parameter tables used in Fig.~3, sensitivity of the optimum frequency and minimum contact resistance to material-parameter variations, comparison of edge-contact-resistance definitions, supporting analytical and simulation results for edge-contact and vertical-contact configurations, \hl{exterior-domain effects, and mesh convergence}.

\begin{acknowledgments}
This work is supported by the Air Force Office of Scientific Research (AFOSR) Grant No. FA9550-22-1-0523 and Singapore 
A*STAR IRG (Grant No. M23M6c0102).
\end{acknowledgments}

\section*{AUTHOR DECLARATIONS}
\subsection*{Conflict of Interest}
The authors have no conflicts to disclose.
\subsection*{Author Contributions}
M. A. Faisal: Formal analysis (lead); Investigation (lead); Methodology (lead); Data curation (lead); Visualization (lead); Writing – original draft (lead); Writing – review \& editing (equal).

C. Y. Kee: Formal analysis (supporting); Methodology (supporting); Resources (lead); Validation (equal); Writing – review \& editing (equal).

P. Zhang: Conceptualization (equal); Methodology (equal); Project administration (equal); Resources (equal); Supervision (equal); Validation (equal); Writing – review \& editing (equal).

L. K. Ang: Conceptualization (equal); Methodology (equal); Supervision (equal); Validation (equal); Writing – review \& editing (equal).

\section*{Data Availability Statement}
The data that support the findings of this study are available within the article and its supplementary material.

\bibliography{reference}

\end{document}


\setcounter{page}{1}
\pagestyle{plain}
\begin{center}

{\fontsize{16}{18}\selectfont \bfseries Supplementary Material for\par}

\vspace{0.45em}

{\fontsize{14}{18}\selectfont \bfseries
AC Contact Resistance of Metal-Semiconductor Interface at THz\par Frequency for Thin-Film Transistors\par
}

\vspace{1.1em}

{\fontsize{12}{14}\selectfont
M. A. Faisal,$^{1}$ Chun Yun Kee,$^{2}$ Peng Zhang,$^{1,*}$ and L. K. Ang$^{2,*}$\par
}

\vspace{0.9em}
\end{center}

{\fontsize{12}{14}\selectfont
$^{1}$ Department of Nuclear Engineering and Radiological Sciences, University of Michigan, Ann Arbor, Michigan 48109-2104, United States\par
}

\vspace{0.35em}

{\fontsize{12}{14}\selectfont
$^{2}$ Science, Mathematics and Technology (SMT), Singapore University of Technology and Design, 8 Somapah Road, 487372, Singapore\par
}

\vspace{0.7em}

{\fontsize{12}{14}\selectfont
$^{*}$ Author to whom correspondence should be addressed: \href{mailto:umpeng@umich.edu}{umpeng@umich.edu};\\ \href{mailto:ricky\_ang@sutd.edu.sg}{ricky\_ang@sutd.edu.sg}\par
}

\clearpage
\noindent{\fontsize{14}{18}\selectfont\bfseries Table of Contents}
\vspace{0.6cm}

\noindent{\fontsize{14}{18}\selectfont\bfseries Section S1.} \ {\fontsize{14}{18}\selectfont Frequency-Dependent Complex Material Response}

\vspace{0.5cm}

\noindent{\fontsize{14}{18}\selectfont\bfseries Section S2.} \ {\fontsize{14}{18}\selectfont Frequency-Dependent Current Flow in Edge Contact}

\vspace{0.5cm}

\noindent{\fontsize{14}{18}\selectfont\bfseries Section S3.} \ {\fontsize{14}{18}\selectfont Frequency-Dependent Bulk Resistance of Metals and Semiconductors}

\vspace{0.5cm}

\noindent{\fontsize{14}{18}\selectfont\bfseries Section S4.} \ {\fontsize{14}{18}\selectfont Material Parameters Used in Fig.~3}

\vspace{0.5cm}

\noindent{\fontsize{14}{18}\selectfont\bfseries Section S5.} \ {\fontsize{14}{18}\selectfont Sensitivity of the Optimum Frequency and Minimum Contact Resistance}

\vspace{0.5cm}

\noindent{\fontsize{14}{18}\selectfont\bfseries Section S6.} \ {\fontsize{14}{18}\selectfont Comparison of Edge-Contact Resistance Definitions}

\vspace{0.5cm}

\noindent{\fontsize{14}{18}\selectfont\bfseries Section S7.} \ {\fontsize{14}{18}\selectfont Frequency-Dependent Current Flow in Vertical Contact}

\vspace{0.5cm}

\noindent{\fontsize{14}{18}\selectfont\bfseries Section S8.} \ {\fontsize{14}{18}\selectfont Effect of Exterior Vacuum and Dielectric Boundaries}

\vspace{0.5cm}

\noindent{\fontsize{14}{18}\selectfont\bfseries Section S9.} \ {\fontsize{14}{18}\selectfont Mesh Convergence Study}

\begin{figure*}
\centering
\includegraphics[width=0.98\textwidth]{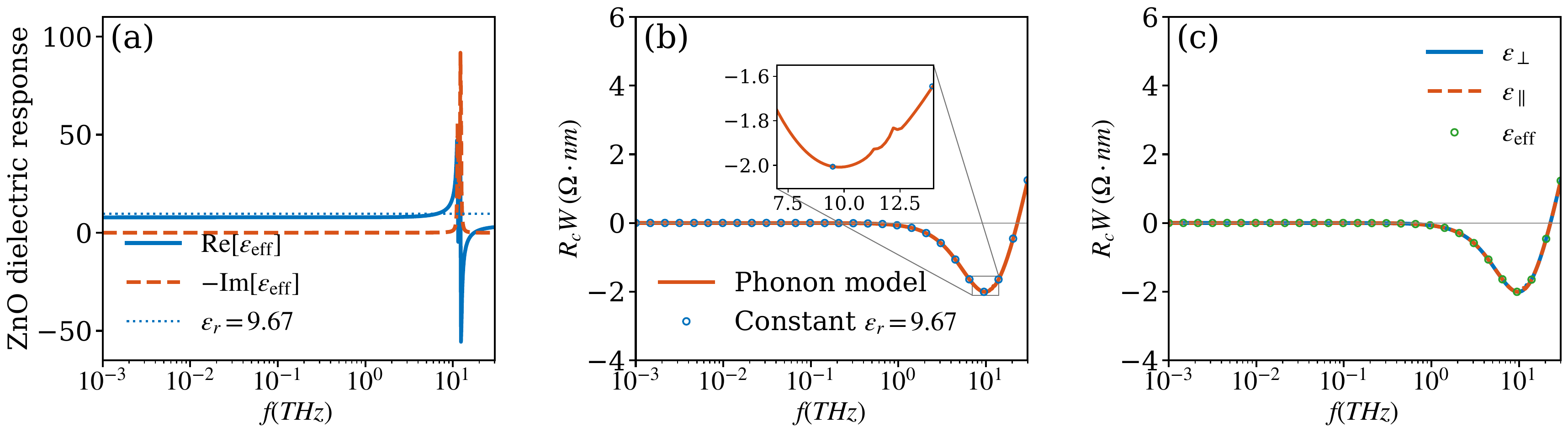}
\caption{
Effect of the frequency dependent ZnO dielectric response.
(a) Real and imaginary (loss) parts of the effective dielectric function of ZnO.
(b) Al--ZnO contact resistance obtained using the constant permittivity
and phonon dispersive equation.
(c) $R_cW$ obtained using $\epsilon_{\perp}$,
$\epsilon_{\parallel}$, and $\epsilon_{\mathrm{eff}}$.
}
\label{fig:S1_dielectric}
\par{\leftskip=0pt\rightskip=0pt\parfillskip=0pt plus 1fil\noindent [alt text: This figure shows the frequency-dependent ZnO dielectric response and its effect on the Al--ZnO contact resistance. Figure (a) shows the real and imaginary (loss) parts of the effective dielectric function. Figure (b) compares the contact resistance for the constant-permittivity and phonon-dispersive models. Figure (c) compares \(R_cW\) using \(\epsilon_{\perp}\), \(\epsilon_{\parallel}\), and \(\epsilon_{\mathrm{eff}}\).]\par}
\end{figure*}

\clearpage
\hl{
\subsection*{Section S1. Frequency-Dependent Complex Material Response}
Our formulation can incorporate a general frequency dependent complex dielectric response using
\(\eta_m(\omega)
=
\sigma_{\mathrm{D},m}(\omega)
+
j\omega\epsilon_0\epsilon_{\mathrm{b},m}(\omega)\).
Therefore, lattice, dielectric-loss, and interband effects can be incorporated for any material using available experimental data. For example, in Figs.~1 and Fig.~6, ZnO is used to examine dielectric dispersion using the measured response of Ashkenov \textit{et al.}~\cite{Ashkenov2003}. The corresponding broadband THz behavior of doped ZnO has also been reported in Ref.~\cite{Wang2015ZnOITO}. The lattice response is described by~\cite{Ashkenov2003}
\begin{equation}
\epsilon_j(\omega)
=
\epsilon_{\infty,j}
\frac{\omega_{\mathrm{LO},j}^{2}-\omega^{2}
+j\gamma\omega}
{\omega_{\mathrm{TO},j}^{2}-\omega^{2}
+j\gamma\omega},
\qquad j=\perp,\parallel .
\label{eq:S_ZnO}
\end{equation}
The parameters are taken from the ZnO film measurements of
Ashkenov \textit{et al.}~\cite{Ashkenov2003}. We use
$\epsilon_{\infty,\perp}=3.61$,
$\epsilon_{\infty,\parallel}=3.76$,
$\tilde{\nu}_{\mathrm{TO},\perp}=409.1~\mathrm{cm^{-1}}$,
$\tilde{\nu}_{\mathrm{LO},\perp}=588.3~\mathrm{cm^{-1}}$,
$\tilde{\nu}_{\mathrm{TO},\parallel}=380~\mathrm{cm^{-1}}$,
$\tilde{\nu}_{\mathrm{LO},\parallel}=574.5~\mathrm{cm^{-1}}$,
and $\tilde{\gamma}=10~\mathrm{cm^{-1}}$.
The corresponding angular-frequency parameters are obtained from
$\omega_{\mathrm{TO},j}=2\pi c\tilde{\nu}_{\mathrm{TO},j}$,
$\omega_{\mathrm{LO},j}=2\pi c\tilde{\nu}_{\mathrm{LO},j}$, and
$\gamma=2\pi c\tilde{\gamma}$.
Using our model, we calculated $R_cW$ from 1~GHz to 30~THz. The ZnO dielectric response is calculated using Eq.~\ref{eq:S_ZnO} with the parameters from Ashkenov \textit{et al.}~\cite{Ashkenov2003}. For a scalar comparison, we use the directional average for randomly
oriented uniaxial grains~\cite{Weaver1981OpticalMetals},
\(
\epsilon_{\mathrm{eff}}(\omega)=
(2\epsilon_{\perp}(\omega)+\epsilon_{\parallel}(\omega))/3\).
In Fig.~\ref{fig:S1_dielectric}(c), the two directional lattice responses
of ZnO are considered separately, showing only a small effect on \(R_cW\).
Using the constant value $\epsilon_r=9.67$, the minimum occurs at
$f_{\min}=9.816$~THz with $R_c^{\min}=-40.194$~m$\Omega$.
With the frequency-dependent effective ZnO dielectric response, the minimum
occurs at $f_{\min}=9.796$~THz with
$R_c^{\min}=-40.175$~m$\Omega$.
Therefore, inclusion of the phonon response causes only a minor change in
$R_c^{\min}W$ and the corresponding $f_{\min}$.
}

\newpage
\subsection*{Section S2. Frequency-Dependent Current Flow in Edge Contact}

\begin{revision}

\begin{figure}
\centering
\includegraphics[width=1\linewidth]{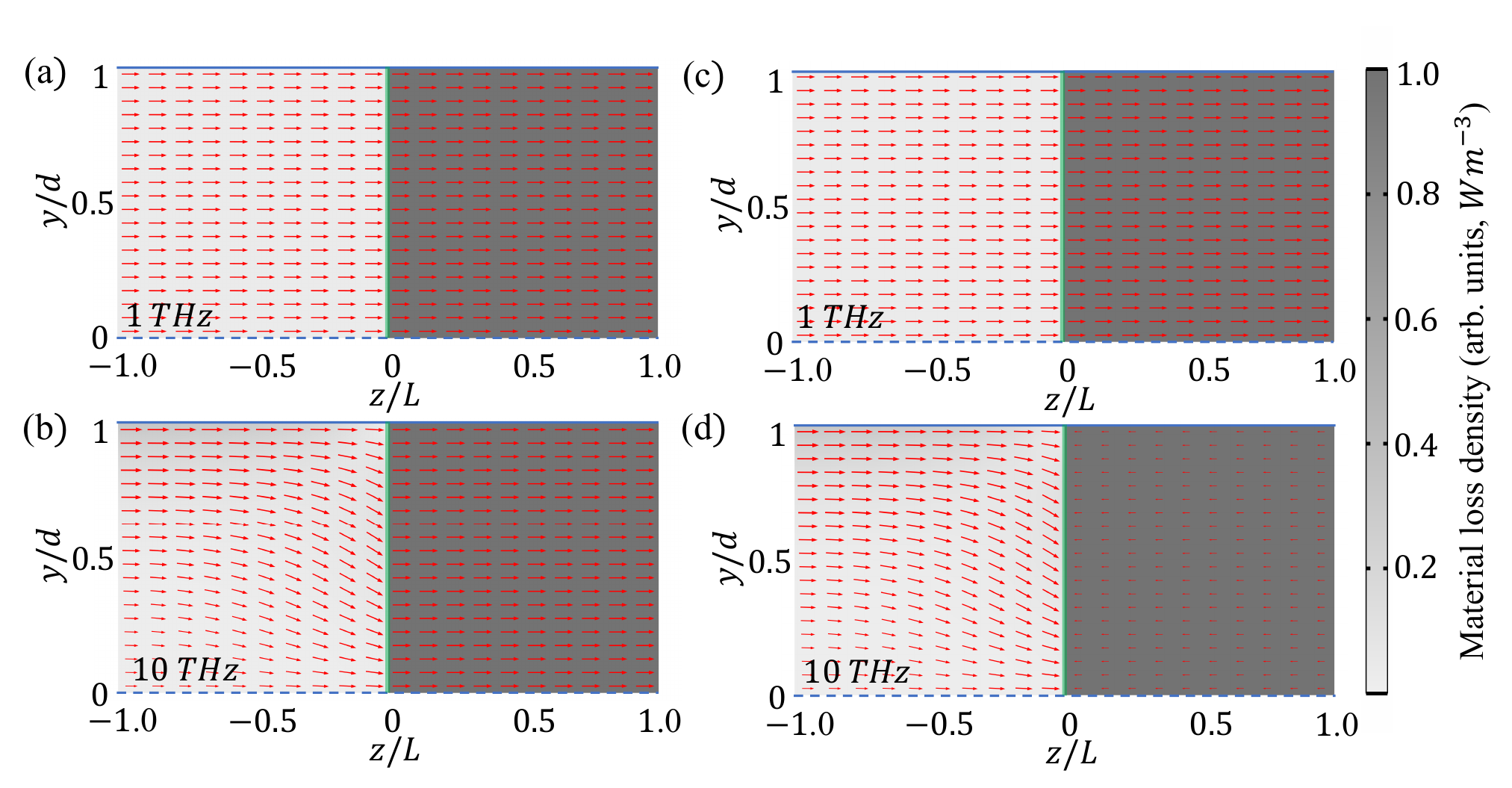}
\caption{Current flow patterns and material loss density (arbitrary units) in the laterally connected (edge contact) Al--ZnO channel, under the conditions specified in Fig.~1(e). Figures (a--b) show the total current flow patterns and material loss density at (a) $f = 1~\mathrm{THz}$, where $R_c = 0$, and (b) $f = 10~\mathrm{THz}$, where $R_c$ is negative. The corresponding conduction-current flow patterns and the same material loss densities at these frequencies are shown in Figs.~(c--d), respectively. Here the current flow is symmetric around the $y/d=0$ axis.}
\label{fig:S1}
\par{\leftskip=0pt\rightskip=0pt\parfillskip=0pt plus 1fil\noindent
[alt text: Figure S2 shows total current and conduction current flow patterns with material loss density for the Al--ZnO edge contact at 1 and 10~THz. The current distribution changes from uniform at 1~THz to reduced crowding at 10~THz, corresponding to zero and negative extracted contact resistance, respectively.]
\par}
\end{figure}

Fig.~\ref{fig:S1} illustrates the frequency dependent current flow patterns and the spatial distribution of material loss in a laterally connected (edge contact) Al--ZnO channel. The conduction-loss density is

\begin{equation}
Q_{\mathrm{cond}}
=
\frac{1}{2}
\operatorname{Re}
\left[
\mathbf{J}_{\mathrm{cond}}\cdot\mathbf{E}^{*}
\right]
=
\frac{1}{2}
\operatorname{Re}
\left[
\sigma_{\mathrm{D}}(\omega)
\right]
|\mathbf{E}|^{2},
\label{eq:S_Qcond}
\end{equation}

where
\begin{equation}
\mathbf{J}_{\mathrm{cond}}
=
\sigma_{\mathrm{D}}(\omega)\mathbf{E}.
\end{equation}

For ZnO, the frequency dependent bound charge permittivity described in Sec.~S1 is complex. Therefore, the corresponding polarization-loss density is

\begin{equation}
Q_{\mathrm{pol}}
=
\frac{1}{2}
\operatorname{Re}
\left[
j\omega\epsilon_{0}
\epsilon_{\mathrm{b}}(\omega)
\right]
|\mathbf{E}|^{2}.
\label{eq:S_Qpol}
\end{equation}

For the $e^{j\omega t}$ convention used here, Eq.~\ref{eq:S_Qpol} may equivalently be written as

\begin{equation}
Q_{\mathrm{pol}}
=
-\frac{1}{2}
\omega\epsilon_{0}
\operatorname{Im}
\left[
\epsilon_{\mathrm{b}}(\omega)
\right]
|\mathbf{E}|^{2}.
\end{equation}

The total material loss density is therefore

\begin{equation}
Q_{\mathrm{loss}}
=
Q_{\mathrm{cond}}
+
Q_{\mathrm{pol}}.
\label{eq:S_Qtotal}
\end{equation}

In the finite-element method (FEM) calculation using COMSOL, the loss density was evaluated from the simulated complex electric field using Eqs.~\ref{eq:S_Qcond} and \ref{eq:S_Qpol}. Therefore, the corresponding integrated real power dissipated in the complete Al--ZnO structure is

\begin{equation}
P_{\mathrm{loss}}
=
\int_{V_{\mathrm{Al}}}
Q_{\mathrm{cond}}\,dV
+
\int_{V_{\mathrm{ZnO}}}
\left(
Q_{\mathrm{cond}}
+
Q_{\mathrm{pol}}
\right)dV.
\label{eq:S_Ploss}
\end{equation}

For an independent terminal power comparison, the real input power is calculated from the terminal voltage and applied current as

\begin{equation}
P_{\mathrm{terminal}}
=
\frac{1}{2}
\operatorname{Re}
\left[
U I^{*}
\right].
\label{eq:S_Pterminal}
\end{equation}

The same excitation, geometry, and constitutive material response are used in both the analytical and finite-element calculations. Table~\ref{table:S_edge_power} compares the integrated loss with the terminal real power, showing good agreement between the two evaluations.

Figs.~\ref{fig:S1}(a--b) show the total-current flow patterns and the corresponding material loss density, while Figs.~\ref{fig:S1}(c--d) present the conduction-current flow patterns at the same frequencies. At zero extracted contact resistance ($R_c=0$), the terminal resistance of the connected structure is equal to the sum of the separately calculated bulk resistances. A negative extracted $R_c$ indicates that the terminal resistance of the connected structure is smaller than this bulk reference. It does not indicate negative local dissipation.

In Fig.~\ref{fig:S1}, the current-flow directions are shown for two cases: (a) $f=1$~THz, where $R_c\approx0~\Omega$, and (b) $f=10$~THz, where $R_c\approx-40$~m$\Omega$. Fig.~\ref{fig:S1}(a) shows an approximately uniform total-current distribution, and Fig.~\ref{fig:S1}(c) shows the corresponding conduction current flow. Fig.~\ref{fig:S1}(b) shows the redistribution of the total current at 10~THz, while Fig.~\ref{fig:S1}(d) shows the corresponding conduction-current component. These current-flow arrows are used only to illustrate the redistribution of the conduction and total current components; the quantitative dissipated power is determined from Eqs.~\ref{eq:S_Qcond}--\ref{eq:S_Ploss}.

\begin{table*}[t]
\caption{\label{table:S_edge_power}
\hl{
Quantitative comparison of the integrated power loss obtained from the analytical and frequency-domain finite-element calculations for the Al--ZnO edge contact in Fig.~\ref{fig:S1}. The same geometry, peak-current excitation ($I=1~\mathrm{A}$), and frequency-dependent material response are used in both calculations.}
}
\begin{ruledtabular}
\begin{tabular}{ccccccc}
Frequency
& Method
& $P_{\mathrm{cond,Al}}$ (W)
& $P_{\mathrm{cond,ZnO}}$ (W)
& $P_{\mathrm{pol,ZnO}}$ (W)
& $P_{\mathrm{loss}}$ (W)
& $P_{\mathrm{terminal}}$ (W)
\\ \hline

$1~\mathrm{THz}$
& Analytical
& 0.267212
& 7129.042951
& 2.550028
& 7131.860191
& 7131.860194
\\

$1~\mathrm{THz}$
& FEM
& 0.267208
& 7129.042951
& 2.550028
& 7131.860188
& 7131.860186
\\

$10~\mathrm{THz}$
& Analytical
& 0.500742
& 22.369753
& 68.579330
& 91.449824
& 91.449816
\\

$10~\mathrm{THz}$
& FEM
& 0.500753
& 22.369753
& 68.579330
& 91.449835
& 91.449724
\end{tabular}
\end{ruledtabular}
\par{\leftskip=0pt\rightskip=0pt\parfillskip=0pt plus 1fil\noindent [alt text: This table compares analytical and FEM power components for the Al--ZnO edge contact at 1 and 10~THz. It lists the Al conduction loss, ZnO conduction loss, ZnO polarization loss, total material loss, and terminal real power, showing close agreement between the two methods and between integrated loss and terminal power.]\par}

\end{table*}
The analytical and FEM results agree closely at both frequencies. The integrated material loss also agrees with the terminal real power, confirming the power calculation and energy balance. The current-flow plots are used only to illustrate current redistribution.
\end{revision}

\clearpage

\subsection*{Section S3. Frequency-Dependent Bulk Resistance of Metals and Semiconductors}
\begin{figure}
\centering
\includegraphics[width=0.8\linewidth]{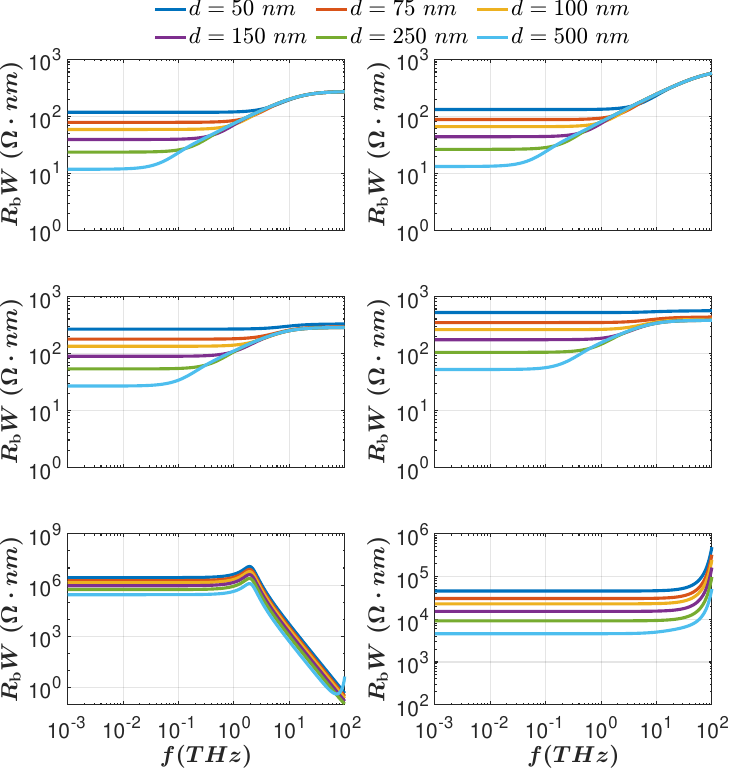}
\caption{Bulk AC resistance $R_{\mathrm{b}}W$ for Au, Al, Mo, Pt, a-Si, and ITO as a function of frequency for half-thicknesses $d=50$--500~nm. The properties of the materials are specified in Table I}
\label{fig:S2}
\par{\leftskip=0pt\rightskip=0pt\parfillskip=0pt plus 1fil\noindent [alt text: Figure S3 shows frequency depended bulk resistance of Au, Al, Mo, Pt, a-Si, and ITO at several film thicknesses. The resistance depends on both material and thickness and changes significantly in the terahertz range.]\par}
\end{figure}

Figure~\ref{fig:S2} shows the frequency-dependent bulk resistance \(R_b\) for the four metals (Au, Al, Mo, Pt) and two semiconductors (a-Si, ITO) used in the main text. The results are shown as $R_{\mathrm{b}}W$ over the 1~GHz--100~THz range for different half-thicknesses ($d$). This bulk contribution is subtracted from the total impedance to determine the contact resistance reported in Fig. 2(a).

\clearpage
\subsection*{Section S4. Material Parameters Used in Fig.~3}

Tables~S2–S4 summarize the design parameters and material properties used to generate the six panels in Fig.~3, corresponding respectively to variations in dc conductivity (Figs.~3(a) and~3(b)), electron relaxation time (Figs.~3(c) and~3(d)), and relative permittivity (Figs.~3(e) and~3(f)).  
All geometrical parameters are kept fixed, and only the material
quantities listed in the corresponding table are varied in each case.
Each of these tables provides a complete set of parameters needed to reproduce the results found in Fig.~3.

\begin{table*}
\caption{\label{table:S1}Design parameters and electrical properties of materials used in Fig.~3(a,b) for studying the effect of dc conductivity}
\begin{ruledtabular}
\begin{tabular}{cccccccc}
Materials
& \parbox[t]{1.25cm}{\centering Length, L}
& \parbox[t]{1.7cm}{\centering Thickness, 2d}
& \parbox[t]{1.1cm}{\centering Width, W}
& \parbox[t]{2cm}{\centering DC Conductivity, $\mathbf{\sigma}_{\mathbf{dc}}$ (S/m)}
& \parbox[t]{1.5cm}{\centering Relative permittivity, $\mathbf{\epsilon}_\mathbf{r}$ }
& \parbox[t]{1.5cm}{\centering Relative permeability, $\mathbf{\mu}_\mathbf{r}$ }
& \parbox[t]{1.5cm}{\centering Electron Relaxation time, $\mathbf{\tau}$(fs)}
\\\hline
\parbox[t]{2cm}{\centering A (Metal)}
& 50 nm	& 100 nm	& 50 nm &	(Varied)	& 1 & 1 & 6.25
\\\hline
\parbox[t]{2cm}{\centering B (Semiconductor)}
& 50 nm	& 100 nm	& 50 nm &	(Varied)	& 9.67	& 1 & 39.2
\end{tabular}
\end{ruledtabular}
\par{\leftskip=0pt\rightskip=0pt\parfillskip=0pt plus 1fil\noindent [alt text: Table S2 summarizes geometry and electrical properties used to study the effect of dc conductivity in Figure~3(a,b). The metal and semiconductor conductivities are varied while the remaining parameters are fixed.]\par}
\end{table*}

\begin{table*}
\caption{\label{table:S2}Design parameters and electrical properties of materials used in Fig.~3(c,d) for examining the influence of
electron relaxation time}
\begin{ruledtabular}
\begin{tabular}{cccccccc}
Materials
& \parbox[t]{1.25cm}{\centering Length, L}
& \parbox[t]{1.7cm}{\centering Thickness, 2d}
& \parbox[t]{1.1cm}{\centering Width, W}
& \parbox[t]{2cm}{\centering DC Conductivity, $\mathbf{\sigma}_{\mathbf{dc}}$ (S/m)}
& \parbox[t]{1.5cm}{\centering Relative permittivity, $\mathbf{\epsilon}_\mathbf{r}$ }
& \parbox[t]{1.5cm}{\centering Relative permeability, $\mathbf{\mu}_\mathbf{r}$ }
& \parbox[t]{1.5cm}{\centering Electron Relaxation time, $\mathbf{\tau}$(fs)}
\\\hline
\parbox[t]{2cm}{\centering A (Metal)}
& 50 nm	& 100 nm	& 50 nm &	$4.25\times10^7$	& 1 & 1 & (Varied)
\\\hline
\parbox[t]{2cm}{\centering B (Semiconductor)}
& 50 nm	& 100 nm	& 50 nm &	$1.48\times10^3$	& 9.67	& 1 & (Varied)
\end{tabular}
\end{ruledtabular}
\par{\leftskip=0pt\rightskip=0pt\parfillskip=0pt plus 1fil\noindent [alt text: Table S3 summarizes geometry and electrical properties used to study the effect of electron relaxation time in Figure~3(c,d). The relaxation times of the metal and semiconductor are varied while the remaining parameters are fixed.]\par}
\end{table*}

\begin{table*}
\caption{\label{table:S3}Design parameters and electrical properties of materials used in Fig.~3(e,f) for analyzing the effect of relative permittivity}
\begin{ruledtabular}
\begin{tabular}{cccccccc}
Materials
& \parbox[t]{1.25cm}{\centering Length, L}
& \parbox[t]{1.7cm}{\centering Thickness, 2d}
& \parbox[t]{1.1cm}{\centering Width, W}
& \parbox[t]{2cm}{\centering DC Conductivity, $\mathbf{\sigma}_{\mathbf{dc}}$ (S/m)}
& \parbox[t]{1.5cm}{\centering Relative permittivity, $\mathbf{\epsilon}_\mathbf{r}$ }
& \parbox[t]{1.5cm}{\centering Relative permeability, $\mathbf{\mu}_\mathbf{r}$ }
& \parbox[t]{1.5cm}{\centering Electron Relaxation time, $\mathbf{\tau}$(fs)}
\\\hline
\parbox[t]{2cm}{\centering A (Metal)}
& 50 nm	& 100 nm	& 50 nm &	$4.25\times10^7$	& (Varied) & 1 & 6.25 
\\\hline
\parbox[t]{2cm}{\centering B (Semiconductor)}
& 50 nm	& 100 nm	& 50 nm &	$1.48\times10^3$	& (Varied)	& 1 & 39.2
\end{tabular}
\end{ruledtabular}
\par{\leftskip=0pt\rightskip=0pt\parfillskip=0pt plus 1fil\noindent [alt text: Table S4 summarizes geometry and electrical properties used to study the effect of relative permittivity in Figure~3(e,f). The metal and semiconductor permittivity are varied while the remaining parameters are fixed.]\par}
\end{table*}

\clearpage
\subsection*{Section S5. Sensitivity of the Optimum Frequency and Minimum Contact Resistance}

\begin{figure*}
    \centering
    \includegraphics[width=0.9\textwidth]{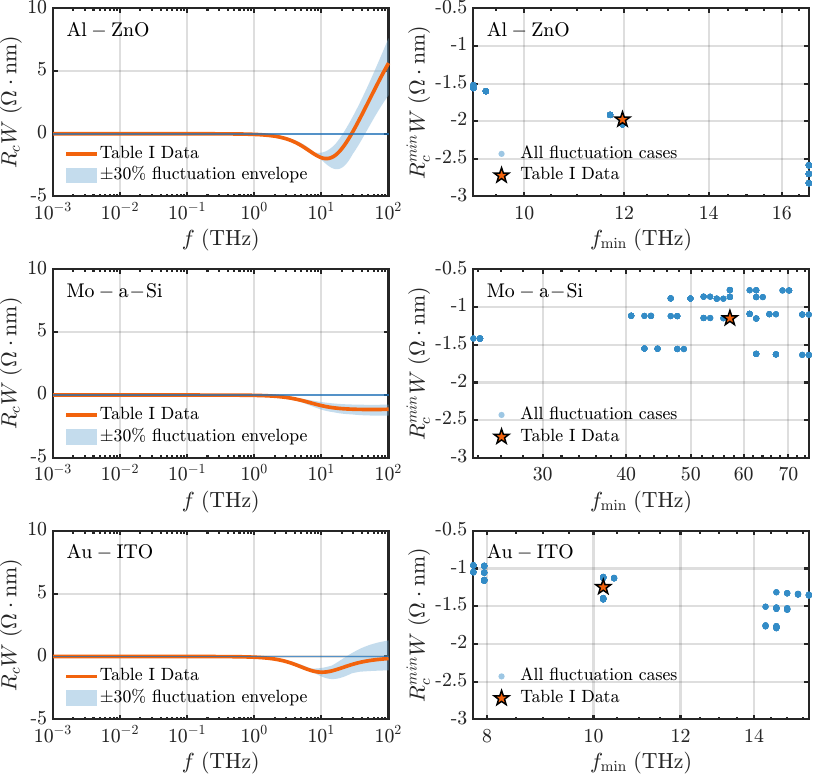}
    \caption{The dc conductivity, relative permittivity, and relaxation time of both materials are varied independently by $\pm30\%$ \hl{from the values reported in Table~I}. The left column shows the nominal Table~I result and the $\pm30\%$ envelope. The right column shows the corresponding optimum frequency and minimum contact resistance for all combinations. Stars indicate the nominal Table~I values.}
    \label{fig:S4_variability}
    \par{\leftskip=0pt\rightskip=0pt\parfillskip=0pt plus 1fil\noindent [alt text: Figure S4 shows sensitivity of the contact resistance, optimum frequency, and minimum contact resistance to plus or minus 30 percent variations in material properties for Al--ZnO, Mo--a-Si, and Au--ITO contacts. All parameter combinations sustain a negative minimum of contact resistance.]\par}
\end{figure*}

\hl{To assess the sensitivity to variations in the reported material properties}, the DC conductivity, relative permittivity, and relaxation time of both materials were varied independently by $\pm 30\%$ of the Table~I values. For example, sensitivity analyses were performed for the Al--ZnO, Mo--a-Si, and Au--ITO contacts. Using the low, nominal, and high value of each parameter gives $3^6=729$ combinations for each material pair. The geometry was kept fixed at $d=50~\mathrm{nm}$, $L_c=L_{\mathrm{sc}}=100~\mathrm{nm}$, and $W=50~\mathrm{nm}$.

Figure~\ref{fig:S4_variability} shows the spread in $R_cW$, the optimum frequency $f_{min}$ (at which the $R_c^{\min}W$ occurs), and the corresponding minimum value. For Al--ZnO, the optimum frequency ranges from $9.11$ to $16.81~\mathrm{THz}$, and $R_c^{\min}W$ ranges from $-2.82$ to $-1.52~\Omega\cdot\mathrm{nm}$. For Mo--a-Si, the corresponding ranges are $23.62$--$75.10~\mathrm{THz}$ and $-1.64$ to $-0.77~\Omega\cdot\mathrm{nm}$. For Au--ITO, they are $7.77$--$15.70~\mathrm{THz}$ and $-1.79$ to $-0.96~\Omega\cdot\mathrm{nm}$. Although the optimum frequency and minimum value change, all $729$ cases retain a negative minimum. Thus, the exact values depend on the material properties, while the negative-resistance behavior remains for equal-thickness Ohmic contacts.

\hl{Our model can include frequency dependent complex material properties when such data are available. Section~S1 demonstrates this using the frequency-dependent ZnO lattice response constructed from experimentally reported parameters. The negative minimum remains nearly unchanged after this correction. This shows that the behavior is not caused by the constant permittivity approximation. The parameter variations in Fig.~\ref{fig:S4_variability} further test the sensitivity to changes in the material-property magnitudes while preserving the same transport and displacement current physics.}

\clearpage
\subsection*{Section S6. Comparison of Edge-Contact Resistance Definitions}

In this work, the edge contact resistance is defined as
\(R_c=\operatorname{Re}[Z_{\mathrm{total}}-Z_{\mathrm{bulk},A}-Z_{\mathrm{bulk},B}]\).
Some semiconductor-contact studies instead use the transmission line method (TLM) definition\cite{Wollandt2025ReliabilityTLM},
\(R_c^{\mathrm{TLM}}=\operatorname{Re}[Z_{\mathrm{total}}-Z_{\mathrm{bulk},B}]\).
Therefore, \(R_c^{\mathrm{TLM}}=R_c+R_{\mathrm{bulk},A}\).
In this definition, the extracted quantity includes the bulk resistance of electrode material A in addition to the interface-related contribution.

As shown in Fig.~S5, if the TLM method is used without measuring the electrode resistance separately, the same relation applies to the edge-contact results in Figs.~2--5. If those results are interpreted using the TLM definition, \(R_{\mathrm{bulk},A}\) must be added to the reported \(R_c\). Therefore, the TLM result is not related to \(R_c\) by a constant vertical offset. As shown in the inset of Fig.~S5(b), \(R_c^{\mathrm{TLM}}\) is smaller than \(R_{\mathrm{bulk},A}\) in the frequency range where the extracted \(R_c\) is negative.

\hl{The directly measurable quantity is the total complex terminal impedance, \(Z_{\mathrm{total}}\), whose real and imaginary parts are shown in Fig.~S5(c). For comparison with the separately calculated bulk materials, we define \(
Z_{\mathrm{ref}}=Z_{\mathrm{bulk},A}+Z_{\mathrm{bulk},B}\). The fractional reduction in terminal resistance relative to this reference is
\(\Delta_R=
(\operatorname{Re}[Z_{\mathrm{total}}]-\operatorname{Re}[Z_{\mathrm{ref}}])/\operatorname{Re}[Z_{\mathrm{ref}}]
\times 100\% ,
\)
as shown in Fig.~S5(d). A negative \(\Delta_R\) means that the terminal resistance of the connected structure is lower than the sum of the separately calculated bulk resistances.}

\begin{figure*}[t]
\centering
\includegraphics[width=0.9\textwidth]{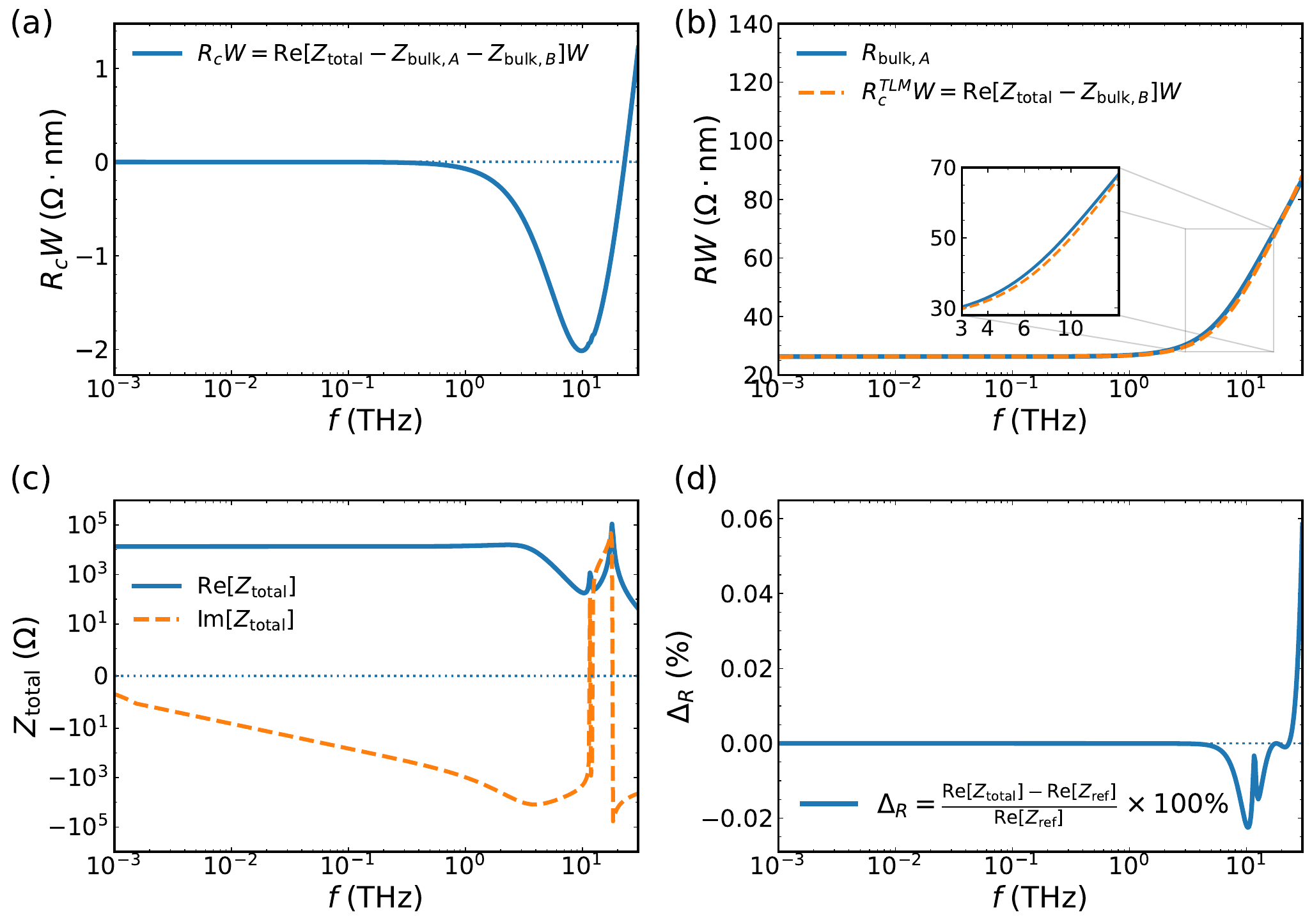}
\caption{\hl{Comparison of the edge-contact-resistance definition used in this work with the transmission line method (TLM) definition for the Al--ZnO contact in Fig.~1(e). (a) Contact resistance obtained by subtracting the bulk resistances of both materials. (b) Bulk resistance of material A and the contact resistance obtained by subtracting only the bulk resistance of material B. (c) Real and imaginary parts of the total complex terminal impedance \(Z_{\mathrm{total}}\). (d) Fractional reduction in terminal resistance relative to the separately calculated bulk reference \(Z_{\mathrm{ref}}=Z_{\mathrm{bulk},A}+Z_{\mathrm{bulk},B}\).}}
\label{fig:S4_Rc_definitions}
\par{\leftskip=0pt\rightskip=0pt\parfillskip=0pt plus 1fil\noindent [alt text: Figure S5 compares two definitions of edge contact resistance for the Al--ZnO contact. Figures (a) and (b) compare the two contact-resistance definitions. Figure (c) shows the real and imaginary parts of the total terminal impedance. Figure (d) shows the fractional reduction in terminal resistance relative to the separately calculated bulk reference.]\par}
\end{figure*}

\clearpage

\subsection*{Section S7. Frequency-Dependent Current Flow in Vertical Contact}

\begin{figure}
\centering
\includegraphics[width=1\linewidth]{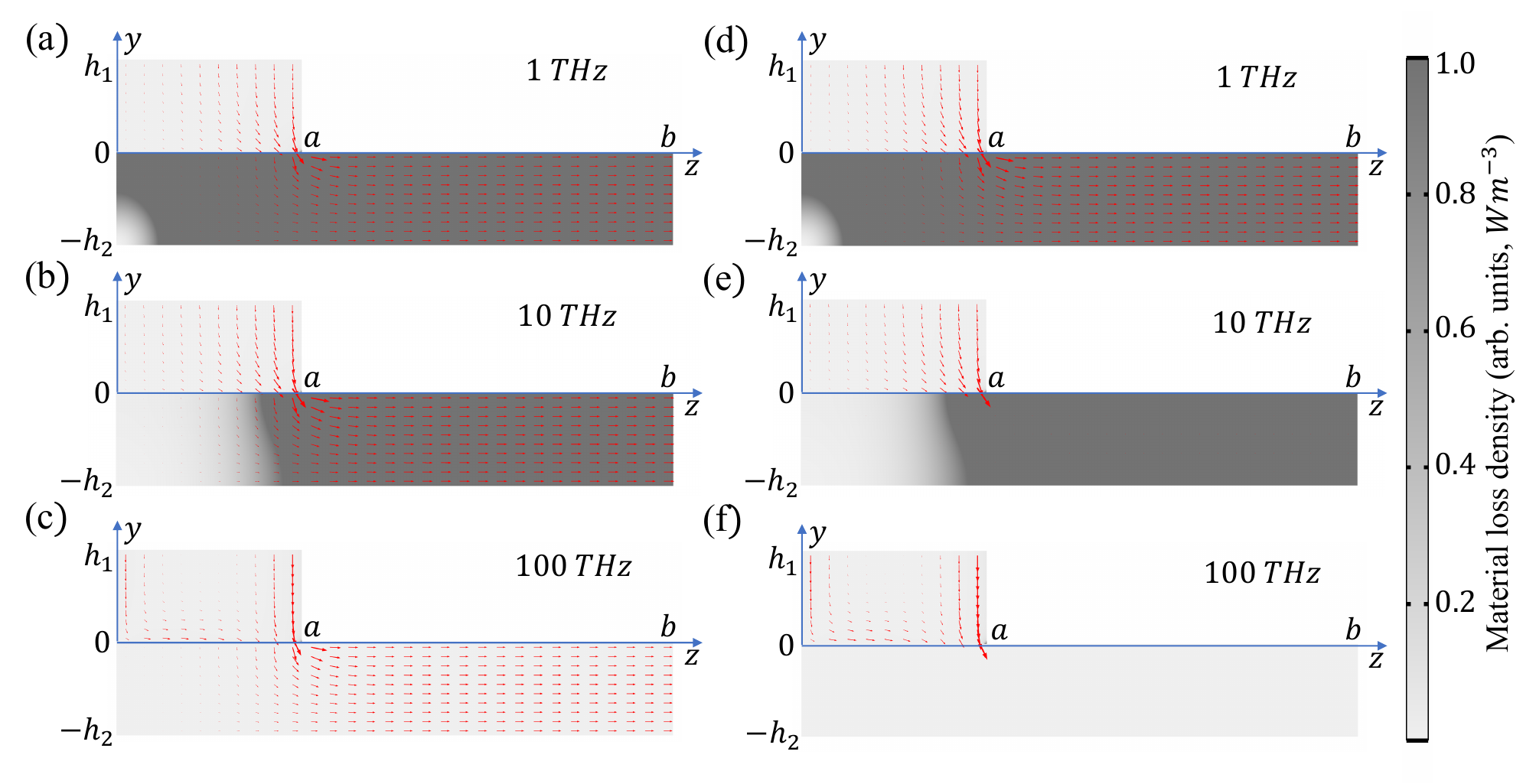}
\caption{\hl{Current flow patterns and material-loss density (arbitrary units) in the vertically connected Al--ZnO channel, under the conditions specified in Fig.~6. The left column shows the total-current flow patterns and material-loss density at $f=1$, $10$, and $100~\mathrm{THz}$. The right column shows the corresponding conduction-current flow patterns and the same material-loss densities.}}
\label{fig:S5}
\par{\leftskip=0pt\rightskip=0pt\parfillskip=0pt plus 1fil\noindent
[\hl{alt text: Figure S6 shows total-current and conduction-current flow patterns with material-loss density for the vertical Al--ZnO contact at 1, 10, and 100~THz. The conduction-current component in ZnO decreases with increasing frequency as the relative contribution of displacement current increases.}]
\par}
\end{figure}

Fig.~\ref{fig:S5} illustrates the frequency-dependent current flow patterns and material-loss behavior in a vertically connected Al--ZnO channel. The same frequency-dependent ZnO dielectric response described in Sec.~S1 is used. Therefore, the material-loss density includes both the conduction and polarization contributions given by Eqs.~\ref{eq:S_Qcond} and \ref{eq:S_Qpol}, and the integrated dissipated power is calculated using Eq.~\ref{eq:S_Ploss}.

The left column of Fig.~\ref{fig:S5} shows the total-current flow patterns and corresponding material-loss density, while the right column shows the conduction-current component. At 1~THz, the structure behaves similarly to the DC case \cite{zhang2014exact}, and most of the total current flows as conduction current. At higher frequencies, the conduction-current component in ZnO is reduced as the relative contribution of displacement current increases.

\hl{The integrated material loss and terminal real power obtained from FEM are listed in Table~\ref{table:S_vertical_power}. The two quantities agree closely at all three frequencies, supporting the validity of our terminal impedance method. The current-flow plots are used only to illustrate the spatial redistribution of the total and conduction-current components, while the dissipated power is determined quantitatively from the integrated loss.}

\begin{table*}[t]
\caption{\label{table:S_vertical_power}
\hl{
Integrated material power loss and terminal real power obtained from the frequency-domain finite-element calculation for the Al--ZnO vertical contact in Fig.~\ref{fig:S5}, using an applied peak current of $I=1~\mathrm{A}$ and the frequency-dependent ZnO dielectric response described in Sec.~S1.}
}
\begin{ruledtabular}
\begin{tabular}{cccccc}
Frequency
& $P_{\mathrm{cond,Al}}$ (W)
& $P_{\mathrm{cond,ZnO}}$ (W)
& $P_{\mathrm{pol,ZnO}}$ (W)
& $P_{\mathrm{loss}}$ (W)
& $P_{\mathrm{terminal}}$ (W)
\\ \hline

$1~\mathrm{THz}$
& 0.251203
& 31685.073186
& 11.333616
& 31696.658090
& 31696.658006
\\

$10~\mathrm{THz}$
& 0.259199
& 99.422482
& 304.801187
& 404.482868
& 404.482864
\\

$100~\mathrm{THz}$
& 0.409270
& 0.271574
& 0.114023
& 0.794861
& 0.794867
\end{tabular}
\end{ruledtabular}
\par{\leftskip=0pt\rightskip=0pt\parfillskip=0pt plus 1fil\noindent
[alt text: This table lists the integrated Al conduction loss, ZnO conduction loss, ZnO polarization loss, total material loss, and terminal real power for the vertical Al--ZnO contact at 1, 10, and 100~THz using the frequency-dependent ZnO dielectric response.]
\par}
\end{table*}
\subsection*{Section S8. Effect of Exterior Vacuum and Dielectric Boundaries}
\label{sec:S8_exterior}
\begin{figure}[t]
    \centering
    \includegraphics[width=0.70\linewidth]{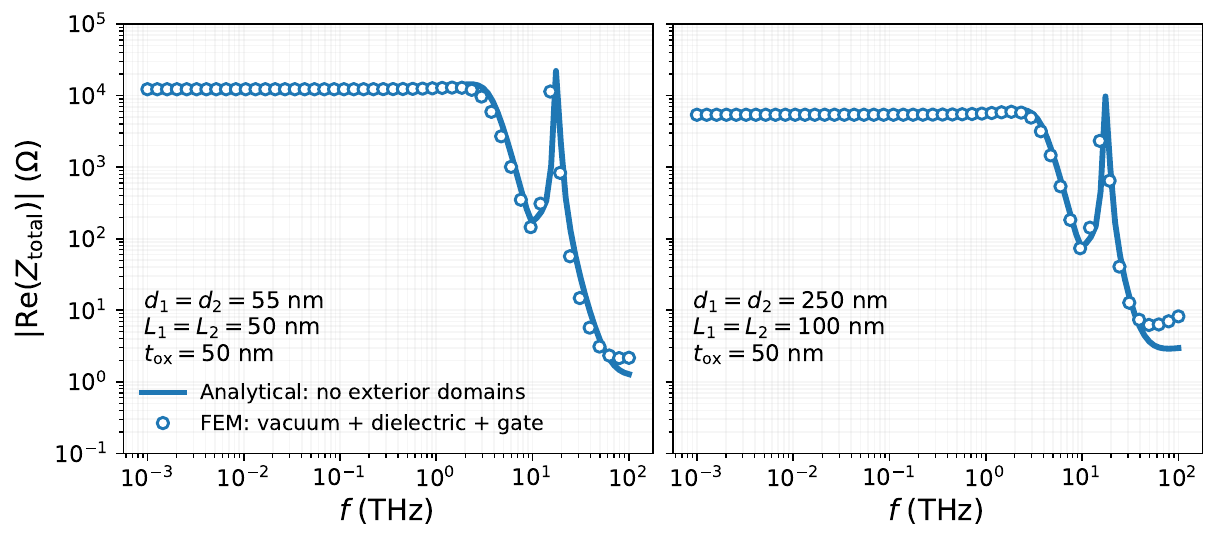}
    \caption{\hl{Effect of exterior vacuum and gate-dielectric boundaries on $\operatorname{Re}(Z_{\mathrm{total}})$ for Al--ZnO contact with $d_1=d_2=55$ and $250~\mathrm{nm}$. For the $55~\mathrm{nm}$ case, $L_1=L_2=50~\mathrm{nm}$, while for the $250~\mathrm{nm}$ case, $L_1=L_2=100~\mathrm{nm}$. Solid lines show our analytical model results without exterior domains, and open circles show the full-wave FEM solution including the exterior vacuum and dielectric.}}
    \label{fig:S8_exterior}
\par{\leftskip=0pt\rightskip=0pt\parfillskip=0pt plus 1fil\noindent [alt text: This figure compares the analytical model without exterior domains with the full-wave FEM solution including exterior vacuum and dielectric boundaries for two film thicknesses. The solutions agree closely at low frequency and deviate more noticeably above approximately 30~THz.]\par}
\end{figure}

\hl{
Figure~\ref{fig:S8_exterior} compares our analytical model with the full-wave solution including the exterior vacuum and dielectric below the channel for $d_1=d_2=55$ and $250~\mathrm{nm}$. Material parameters are taken from Table~I, with the frequency dependent ZnO response from Sec.~S1. The comparison is performed using the terminal quantity \(\operatorname{Re}(Z_{\mathrm{total}})\), as the reference used to determine \(R_cW\) in our model does not include the exterior domain. The two solutions agree closely over the low-frequency range and follow the same frequency-dependent trend. Above approximately $30~\mathrm{THz}$, the exterior-domain solution begins to deviate more noticeably. In this regime, the FEM solution described in the Methods section can be used. At very high frequencies, the full exterior-domain solution deviates, while Fig.~\ref{fig:S8_exterior} shows that our model still captures the overall trend.
}

\clearpage

\subsection*{Section S9. Mesh Convergence Study}
\begin{figure*}[t]
\centering
\includegraphics[width=0.75\textwidth]{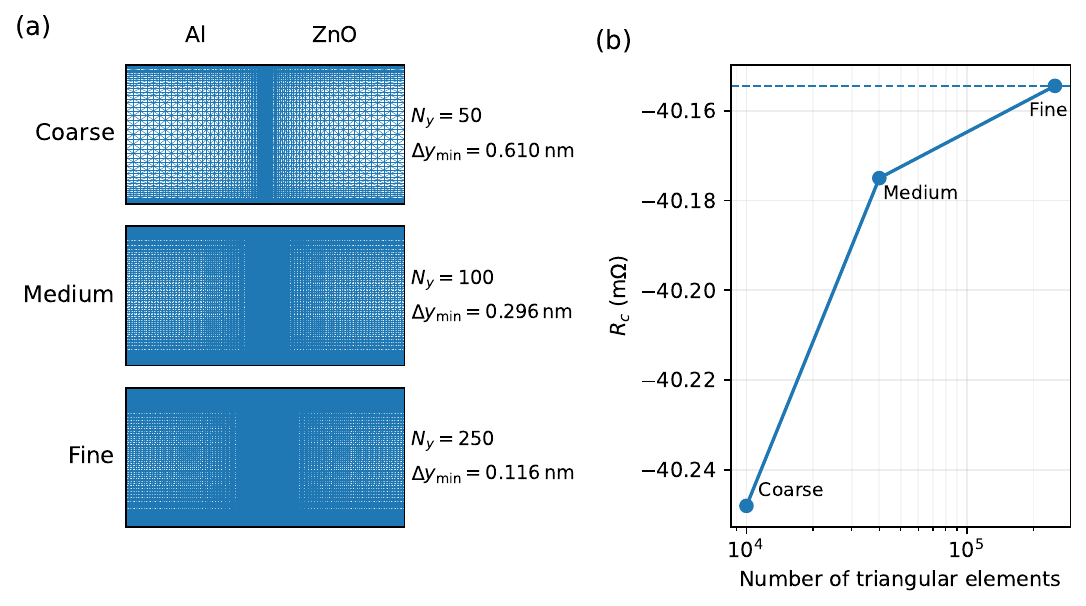}
\caption{
\hl{Mesh convergence for the Al--ZnO edge contact at $10$~THz.
(a) Coarse, medium, and fine meshes with $N_y=50$, $100$, and $250$.
(b) Extracted $R_c$ versus the number of triangular elements.}
}
\label{fig:S9_mesh}
\par{\leftskip=0pt\rightskip=0pt\parfillskip=0pt plus 1fil\noindent [alt text: This figure shows the mesh-convergence study for the Al--ZnO edge contact at 10~THz. Figure (a) shows the coarse, medium, and fine meshes. Figure (b) shows the extracted contact resistance approaching a stable value as the number of mesh elements increases.]\par}
\end{figure*}

\hl{
A mesh convergence study was performed for the Al--ZnO edge contact in Fig.~1(e) at $f=10$~THz. The same geometry and frequency-dependent material properties used in the main calculation were retained. Three meshes were tested, with $N_y=50$, $100$, and $250$, as shown in Fig.~\ref{fig:S9_mesh}. The mesh was refined near the upper and lower surfaces and near the Al--ZnO interface, where the field varies most strongly. The extracted contact resistance approaches a stable value as the mesh is refined. The medium and fine meshes give very similar values of $R_c$, with a difference of only about $0.05\%$. 
}
\bibliography{reference}